\documentclass[aps,prl,reprint,floatfix,superscriptaddress,amsmath,amssymb]{revtex4-2}
\usepackage[T1]{fontenc}
\usepackage{newtxtext}
\usepackage{newtxmath}
\usepackage{microtype}
\usepackage{xcolor}
\definecolor{linkblue}{HTML}{184D94}
\usepackage{bm}
\usepackage{mathrsfs}
\DeclareFontFamily{U}{rsfs}{\skewchar\font127 }
\DeclareFontShape{U}{rsfs}{m}{n}{<-6.5>rsfs5 <6.5-8>rsfs7 <8->rsfs10}{}
\usepackage{booktabs}
\usepackage{needspace}
\usepackage{graphicx}
\makeatletter
\let\auto@bib@innerbib\@empty
\makeatother
\usepackage{hyperref}
\hypersetup{colorlinks=true,linkcolor=linkblue,citecolor=linkblue,urlcolor=linkblue,filecolor=linkblue,unicode=true,bookmarksnumbered=true,bookmarksopen=false}
\makeatletter
\renewcommand{\section}{%
  \@startsection{section}{1}{\z@}{-10pt plus -2pt minus -2pt}%
    {5pt plus 1pt minus 1pt}{\normalfont\small\mdseries\centering}}
\renewcommand{\subsection}{%
  \@startsection{subsection}{2}{\z@}{-8pt plus -2pt minus -2pt}%
    {4pt plus 1pt minus 1pt}{\normalfont\normalsize\mdseries\itshape\centering}}
\makeatother
\newcommand{\matterheading}[1]{%
  \par\addvspace{9pt plus 2pt minus 2pt}%
  \begingroup\centering\phantomsection\addcontentsline{toc}{subsection}{#1}%
  \normalfont\normalsize\mdseries\itshape #1\par\endgroup
  \nobreak\vspace{4pt plus 1pt minus 1pt}\noindent\ignorespaces}
\newcommand{\runinheading}[2][subsubsection]{%
  \par\addvspace{3pt plus 1pt minus 1pt}%
  \indent\phantomsection\addcontentsline{toc}{#1}{#2}%
  \textit{#2.}---\ignorespaces}

\makeatletter
\newenvironment{inlinefigure}{\par\medskip\noindent\begin{minipage}{\linewidth}\def\@captype{figure}\centering}{\end{minipage}\par\medskip}
\newenvironment{inlinetable}{\par\medskip\noindent\begin{minipage}{\linewidth}\def\@captype{table}\centering}{\end{minipage}\par\medskip}
\makeatother
\newcommand{\statementtype}[2]{%
  \newcounter{#1}%
  \newenvironment{#1}[1][]{%
    \par\addvspace{2pt plus 1pt minus 1pt}%
    \indent\refstepcounter{#1}%
    \textbf{#2~\csname the#1\endcsname}%
    \if\relax\detokenize{##1}\relax\else\ (##1)\fi
    .\nobreak\hskip .4em\relax\ignorespaces
  }{\par\addvspace{2pt plus 1pt minus 1pt}}}
\statementtype{definition}{Definition}
\statementtype{lemma}{Lemma}
\statementtype{theorem}{Theorem}
\statementtype{corollary}{Corollary}
\statementtype{example}{Example}
\statementtype{proposition}{Proposition}
\newcommand{\id}{\mathbb I}
\newcommand{\Tr}{\operatorname{Tr}}

\newcommand{\diag}{\operatorname{diag}}
\newcommand{\C}{\mathrm C}
\newcommand{\Q}{\mathrm Q}
\newcommand{\Ic}{\overline{\mathcal I}}
\newcommand{\KG}{K_G^{\mathbb R}}
\newcommand{\eps}{\bm\epsilon}
\newcommand{\E}{\mathbb E}
\newcommand{\bs}{\mathcal B}
\newcommand{\gm}{\mathcal S}
\newcommand{\trans}{^{\mathsf T}}
\newcommand{\setE}{\mathcal E}
\newcommand{\setK}{\mathcal K}
\newcommand{\norm}[1]{\lVert #1\rVert}

\begin{document}
\microtypesetup{activate=false}
\title{A systematic framework for constructing explicit Bell inequalities in general quantum networks}

\author{Yanning Jia}
\affiliation{School of Mathematical Sciences, Beijing University of Posts and Telecommunications, Beijing, China}
\affiliation{Key Laboratory of Mathematics and Information Networks, Beijing University of Posts and Telecommunications, Ministry of Education, Beijing, China}
\affiliation{State Key Laboratory of Networking and Switching Technology, Beijing University of Posts and Telecommunications, Beijing, China}
\author{Mengyan Li}
\affiliation{School of Mathematical Sciences, Beijing University of Posts and Telecommunications, Beijing, China}
\affiliation{Key Laboratory of Mathematics and Information Networks, Beijing University of Posts and Telecommunications, Ministry of Education, Beijing, China}
\affiliation{State Key Laboratory of Networking and Switching Technology, Beijing University of Posts and Telecommunications, Beijing, China}
\author{Fenzhuo Guo}
\email{gfenzhuo@bupt.edu.cn}
\affiliation{School of Mathematical Sciences, Beijing University of Posts and Telecommunications, Beijing, China}
\affiliation{Key Laboratory of Mathematics and Information Networks, Beijing University of Posts and Telecommunications, Ministry of Education, Beijing, China}
\affiliation{State Key Laboratory of Networking and Switching Technology, Beijing University of Posts and Telecommunications, Beijing, China}
\author{Haifeng Dong}
\affiliation{School of Instrumentation Science and Opto-Electronics Engineering, Beihang University, Beijing, China}
\author{Fei Gao}
\affiliation{State Key Laboratory of Networking and Switching Technology, Beijing University of Posts and Telecommunications, Beijing, China}

\begin{abstract}
We develop a unified framework based on the universal
exclusivity of local linear combinations that offers
considerable flexibility in designing explicit nonlinear Bell
inequalities for general quantum networks while ensuring that we
can determine their tight classical and quantum bounds and
explicitly construct strategies attaining them. The framework
allows multipartite sources and arbitrarily many measurement
inputs per party, with the sole topological requirement that at
least two parties are independent. A complete characterization
of universally exclusive families of local linear combinations
naturally yields two classes of constructions. The first, based
on single linear combinations, can be viewed as extending
bipartite full-correlation Bell inequalities to general quantum
networks. For arbitrary real coefficient matrices defining these
bipartite inequalities, we derive tight classical and quantum
bounds on the resulting network Bell expression even when
existing product bounds are unattainable. For the second, based
on paired sums and differences of two local observables, we
introduce a method combining measurement graphs and weight
matrices (MGWM). Several examples demonstrate that the
flexibility of MGWM enables us to achieve larger
quantum-to-classical bound ratios than existing inequalities and
reveal network nonlocality they fail to detect within the same
network Bell scenario. Finally, we determine and compare the
suprema of these ratios for the two classes, revealing how the
choice and pairing of local linear combinations affect the
limits of relative quantum violations.
\end{abstract}

\maketitle

\microtypesetup{activate=true}
% Keep display spacing natural when a column ends before a theorem.
\raggedbottom
% ===== Introduction =====
\runinheading[section]{Introduction}\label{sec:introduction}%
In a quantum network, parties can generate correlations by performing
local measurements on quantum systems distributed by independent
sources~\cite{Tavakoli2022Networks}.
These correlations exhibit network nonlocality if they cannot be
reproduced by a network local
model~\cite{Fritz2012Scenarios,Tavakoli2022Networks}.
Network nonlocality is a fundamental resource
for quantum information tasks~\cite{Tavakoli2022Networks,LeeHoban2018Networks,
Luo2020CausalHierarchy,Renou2018EntangledMeasurements,Sekatski2023TriangleRandomness}.
It can be revealed by violations of network Bell
inequalities~\cite{Tavakoli2022Networks}.
Source independence generally makes the set of network local
correlations nonconvex, motivating the construction of nonlinear Bell
inequalities~\cite{Rosset2016Nonlinear}.

Nonlinear Bell inequalities have been constructed for
bilocal~\cite{Branciard2010,Branciard2012},
star-shaped~\cite{Tavakoli2014Star},
chain-shaped~\cite{Mukherjee2015Nlocal}, and
tree-shaped~\cite{YangQiHou2021Tree,YangQiHou2022Forked} networks
with two measurement inputs per party.
More measurement settings can improve security
tests~\cite{Masanes2011Security,LeeHoban2018Networks,Poderini2020},
lower detector efficiency thresholds~\cite{Vertesi2010Detection,Brunner2014Bell},
and reveal nonlocality in a wider range of quantum
states~\cite{CollinsGisin2004Relevant,Vertesi2008Werner,Designolle2024Symmetric}.
In light of these advantages, multi-input nonlinear Bell inequalities
have been developed for specific network topologies, including
bilocal~\cite{Sasmal2023Asymmetric,Michalski2026Bilocal}
and star-shaped~\cite{Poderini2020,Sasmal2023Asymmetric,MunshiPan2022,
MunshiKumarPan2021,Tavakoli2016Multipartite} networks,
a seven-party tree-tensor network~\cite{YangQiHou2023Multiinput}, and
chain-shaped networks~\cite{KumarPan2022Chain}.

The diversity of network topologies encountered in practical
applications calls for a systematic approach to constructing
nonlinear Bell inequalities for general quantum networks.
Chaves~\cite{Chaves2016Polynomial} pioneered the use of
Fourier--Motzkin elimination to derive polynomial Bell inequalities,
but the computational complexity of this approach limits its
applicability to large networks.
Rosset \emph{et al.}~\cite{Rosset2016Nonlinear} and
Tavakoli~\cite{Tavakoli2016Noncyclic} developed iterative methods
for constructing network Bell inequalities by successively adding
bipartite and multipartite sources, respectively, with two inputs
per new party.
These approaches provide systematic procedures for deriving Bell
inequalities but do not yield explicit expressions for general networks.
Subsequently, Luo~\cite{Luo2018Efficient} addressed this problem
for general networks with two inputs per party.
Motivated by the advantages of multiple measurement inputs,
Xiao \emph{et al.}~\cite{Xiao2026Unbounded} recently constructed
nonlinear Bell inequalities for networks with arbitrarily many inputs
per party, but their construction is restricted to bipartite sources.
Constructing explicit nonlinear Bell inequalities for general networks
with both multipartite sources and arbitrarily many measurement inputs
remains challenging.
Even in a fixed network Bell scenario, different Bell inequalities
can reveal different sets of nonlocal
correlations~\cite{Epping2014Optimisation,Xu2023Graph,
Cieslinski2026Tomography,He2010Continuous,Tavakoli2021Elegant,
Polino2023Triangle,Chaves2021Freedom,FraserWolfe2018Triangle},
highlighting the importance of flexibility in their design.

\widowpenalty=10000
\hyphenpenalty=100
In this Letter, we use universal exclusivity to develop a
systematic and flexible framework for designing explicit
nonlinear Bell inequalities in the general quantum networks
described above.
For each inequality, we determine the tight classical and
quantum bounds via two finite-dimensional convex programs
and construct explicit optimal strategies.
By fully characterizing universally exclusive local linear
combinations, we obtain two classes of constructions.
The first, based on \emph{single linear combinations},
can be viewed as extending a set of bipartite full-correlation
Bell inequalities with real coefficient matrices to general
quantum networks, recovering many existing inequalities
for more restricted networks~\cite{Sasmal2023Asymmetric,
Michalski2026Bilocal,MunshiPan2022,MunshiKumarPan2021,
Xiao2026Unbounded,Tavakoli2017,Hsu2024}.
Our bounds are tight for arbitrary coefficient matrices,
whereas earlier product bounds~\cite{Xiao2026Unbounded,
Tavakoli2017,Hsu2024} need not be.
We establish a necessary and sufficient condition for
tightness and prove that, when it fails, another set of
bipartite inequalities always yields a tight product bound
for the same network Bell expression.
For example, we analytically derive the tight classical
and quantum bounds for Hsu's asymmetric bilocal
inequalities~\cite{Hsu2024} with unattainable product
bounds and construct new coefficient matrices that
recover them via the product formula.
The second, based on \emph{paired sum-and-difference
combinations}, introduces a design method using measurement
graphs and weight matrices (MGWM).
We study how restrictions on local linear combinations
and their pairings simplify Bell expressions and the
corresponding convex programs.
We derive tight bounds in closed form for a symmetrically
weighted family encompassing several known network Bell
inequalities~\cite{Branciard2012,Tavakoli2014Star,
Mukherjee2015Nlocal,Luo2018Efficient}.
In the same network Bell scenario, MGWM inequalities can
reveal nonlocal correlations undetected by existing
inequalities~\cite{Branciard2012,Luo2018Efficient,
Xiao2026Unbounded}.
For example, in a bilocal network with two Bell pairs mixed
with white noise, MGWM lowers the critical visibility from
$0.94672$ (BRGP) to $0.85653$ at fixed measurements.
The End Matter further shows how MGWM can yield higher
quantum-to-classical bound ratios than several existing
inequalities~\cite{Sasmal2023Asymmetric,Michalski2026Bilocal,
Xiao2026Unbounded,Tavakoli2017}, improve the detection of
network nonlocality~\cite{Branciard2012,Luo2018Efficient,
Xiao2026Unbounded}, and distinguish network topologies.
Finally, for $k$ independent parties, we determine and compare
the suprema of this ratio for both classes, revealing how
local linear combinations and their pairings constrain
relative quantum violations.

% ===== Network scenario, construction, tight bounds and classification =====
\section{Network scenario}\label{sec:scenario}
\begin{figure}[!b]
\centering
\includegraphics[width=.96\columnwidth]{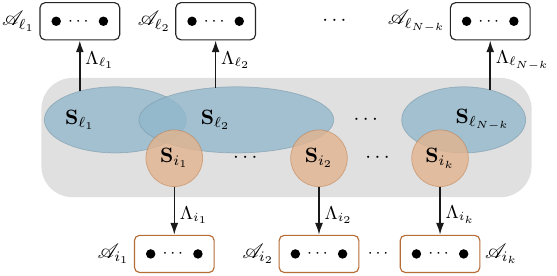}
\caption{Boxes denote parties in $\mathcal I$ (orange) and $\Ic$
(black). Shaded regions represent source sets $\mathbf S_i$,
with overlaps indicating shared sources. Each orange region may
contain multiple sources. Dots and arrows denote subsystems and
incoming hidden variables $\Lambda_i$, respectively.}
\label{fig:network-scenario}
\end{figure}

Consider a network, possibly with cycles, comprising $N$ parties
$\mathscr A_1,\ldots,\mathscr A_N$ and $M$ independent sources
$\mathscr S_1,\ldots,\mathscr S_M$
(Fig.~\ref{fig:network-scenario}).
Each source $\mathscr S_h$ distributes subsystems to the parties
indexed by $\mathcal V_h\subseteq[N]$, where $|\mathcal V_h|\geq2$
and $[n]:=\{1,\ldots,n\}$.
Let $\mathbf S_i:=\{\mathscr S_h:i\in\mathcal V_h\}$ denote the
set of sources connected to $\mathscr A_i$.
We select $k\geq2$ independent parties in a fixed order
$i_1,\ldots,i_k$ and write $\mathcal I:=\{i_1,\ldots,i_k\}$
and $\Ic:=[N]\setminus\mathcal I$.
Independence requires the source sets $\mathbf S_i$ for
$i\in\mathcal I$ to be nonempty and pairwise disjoint.
Each party $\mathscr A_i$ receives a measurement input $x_i$
and returns a binary outcome $a_i\in\{0,1\}$.
The numbers of inputs are arbitrary and finite and may differ
across parties.
We write $x_{i_\alpha}\in[m_\alpha]$ for $\alpha\in[k]$ and
$x_\ell\in[n_\ell]$ for $\ell\in\Ic$.
The network correlations are described by $p(\bm a|\bm x)$,
where $\bm a=(a_1,\ldots,a_N)$ and $\bm x=(x_1,\ldots,x_N)$.

In a network-local hidden-variable model~\cite{Tavakoli2022Networks},
each source $\mathscr S_h$ independently distributes a hidden
variable $\lambda_h$ according to a probability measure $\mu_h$.
Writing $\Lambda_i:=\{\lambda_h:\mathscr S_h\in\mathbf S_i\}$
for the hidden variables received by $\mathscr A_i$, we have
\begin{equation}
p(\bm a|\bm x)
=\int\prod_{h=1}^{M}d\mu_h(\lambda_h)
\prod_{i=1}^{N}p_i(a_i|x_i,\Lambda_i),
\label{eq:local}
\end{equation}
where $p_i$ is the local response function of $\mathscr A_i$.
In the quantum model, each source $\mathscr S_h$ distributes a
state $\rho_h$, and each party $\mathscr A_i$ performs a binary
positive-operator-valued measure
$\{E_{i,a_i|x_i}\}_{a_i=0,1}$ on all its subsystems.
The local dimensions are arbitrary and finite.
The resulting correlations are
$p(\bm a|\bm x)=\Tr[\rho\bigotimes_i E_{i,a_i|x_i}]$,
where $\rho=\bigotimes_h\rho_h$, with tensor factors grouped
by party.
Assigning the value $(-1)^{a_i}$ to outcome $a_i$, we denote
the observable $E_{i,0|x_i}-E_{i,1|x_i}$ by $A_{i,x_i}$ for
$i\in\mathcal I$ and by $B_{i,x_i}$ otherwise.
The full correlator is
$\langle\prod_{i\in\mathcal I}A_{i,x_i}
\prod_{\ell\in\Ic}B_{\ell,x_\ell}\rangle
=\sum_{\bm a}(-1)^{\sum_i a_i}p(\bm a|\bm x)$.

\section{Nonlinear Bell inequalities}\label{sec:construction}
Choose positive integers $n,d_1,\ldots,d_n$.
At each of the first $k-1$ independent parties
$\mathscr A_{i_\alpha}$, we choose a real coefficient matrix
$M^{(\alpha)}\in\mathbb R^{n\times m_\alpha}$ and form
$n$ linear combinations of observables
$R_{\alpha j}=\sum_{x=1}^{m_\alpha}
M^{(\alpha)}_{jx}A_{i_\alpha,x}$ for $j\in[n]$.
For each $j$, we choose a real coefficient matrix
$G^{(j)}\in\mathbb R^{d_j\times m_k}$ at the last independent
party $\mathscr A_{i_k}$ and form $d_j$ linear combinations
$D_{jr}=\sum_{x=1}^{m_k}G^{(j)}_{rx}A_{i_k,x}$
for $r\in[d_j]$.
For marginal correlations, $R_{\alpha j}$ or $D_{jr}$ may
instead equal $c\id$, $c\in\mathbb R$.
For each $j$, we pair the same product
$\prod_{\alpha=1}^{k-1}R_{\alpha j}$ with each of the $d_j$
combinations $D_{j1},\ldots,D_{j,d_j}$, which must satisfy
the following condition.

\begin{definition}[Universal exclusivity]\label{def:exclusive}%
For a deterministic assignment
$\eps=(\epsilon_1,\ldots,\epsilon_{m_k})\in\{\pm1\}^{m_k}$,
evaluate $D_{jr}(\eps)$ via $A_{i_k,x}\mapsto\epsilon_x$,
$\id\mapsto1$.
For fixed $j$, we call $\{D_{jr}\}_{r=1}^{d_j}$
\emph{universally exclusive} if, for every such assignment,
at most one $D_{jr}(\eps)$ is nonzero, i.e.,
$D_{jr}(\eps)D_{jr'}(\eps)=0$ for all $r\ne r'$.
\end{definition}

Each remaining party $\mathscr A_\ell$, $\ell\in\Ic$, assigns
distinct measurement inputs $x_\ell(j)\in[n_\ell]$ to distinct
$j\in[n]$, requiring $n_\ell\geq n$.
Writing $\bs_j=\prod_{\ell\in\Ic}B_{\ell,x_\ell(j)}$,
we define the $j$th \emph{correlation group}
$\{T_{jr}\}_{r=1}^{d_j}$ by
\begin{equation}
T_{jr}=\langle X_jD_{jr}\rangle,\qquad
X_j=\bs_j\prod_{\alpha=1}^{k-1}R_{\alpha j}.
\label{eq:shared}
\end{equation}
Assigning a nonnegative weight $w_{jr}$ to each correlation
term, we obtain the nonlinear Bell inequality
\begin{equation}
\gm=\sum_{j=1}^{n}\sum_{r=1}^{d_j}
w_{jr}|T_{jr}|^{1/k}\leq\beta_\C,
\label{eq:score}
\end{equation}
where $\beta_\C$ is the maximum of $\gm$ over all network-local
correlations on the given network topology.

% ===== Tight classical and quantum bounds =====
\section{Tight classical and quantum bounds}\label{sec:bounds}
Universal exclusivity (Definition~\ref{def:exclusive}) has
the following properties.

\begin{lemma}\label{lem:anti}%
Fix $j$. (i) \emph{Classical model.}
Under universal exclusivity, every $\eps\in\{\pm1\}^{m_k}$
admits a common sign $s_j(\eps)\in\{\pm1\}$ satisfying
$s_j(\eps)D_{jr}(\eps)=|D_{jr}(\eps)|$ for all $r\in[d_j]$.

(ii)~\emph{Quantum model.}
Universal exclusivity holds if and only if the $D_{jr}$
anticommute pairwise for every choice of binary projective
observables at $\mathscr A_{i_k}$, i.e.,
$\{D_{jr},D_{jr'}\}=0$ for all $r\ne r'$.
\end{lemma}
For the proof, see Supplemental Material (SM)~\cite{SM}, Sec.~A.1.

Lemma~\ref{lem:anti} yields the tight bounds on $\gm$.

\begin{samepage}
\begin{theorem}[Tight bounds and optimal strategies]\label{thm:bounds}%
Suppose each group satisfies universal exclusivity and each
$\mathscr A_\ell$, $\ell\in\Ic$, uses distinct inputs for
distinct groups. Then
\begin{equation}
\begin{aligned}
\beta_\C
&=\max_{\substack{\mu^{(\alpha)}\in\mathcal P_{m_\alpha}\\
                   \alpha\in[k]}}
\sum_{j=1}^{n}\norm{\bm z_j^\C}_1,\\
\beta_\Q
&=\max_{\substack{Q^{(\alpha)}\in\setE_{m_\alpha}\\
                   \alpha\in[k]}}
\sum_{j=1}^{n}\norm{\bm z_j^\Q}_{q_k}.
\end{aligned}
\label{eq:bounds}
\end{equation}
These finite-dimensional convex programs give tight bounds.
Each optimizer yields an explicit optimal strategy.
Even with multipartite sources, we attain $\beta_\Q$ using
bipartite maximally entangled states and product measurements
across sources at the remaining parties
(see SM, Secs.~A.2--A.4).
\end{theorem}
\end{samepage}

\phantomsection\label{eq:local-domains}%
In Eq.~\eqref{eq:bounds}, $\mu^{(\alpha)}$ and $Q^{(\alpha)}$
denote, respectively, the distribution over deterministic
assignments and the local measurement correlation matrix
shared by all linear combinations at $\mathscr A_{i_\alpha}$.
The feasible sets are
$\mathcal P_m=\{\mu\in\mathbb R_{\geq0}^{2^m}:
\allowbreak\sum_{\eps\in\{\pm1\}^m}\mu(\eps)=1\}$ and
$\setE_m=\{Q\in\mathbb R^{m\times m}:
\allowbreak Q=Q\trans\succeq0,\ Q_{xx}=1\}$.
Here $Q^{(\alpha)}_{xy}
=\langle\{A_{i_\alpha,x},A_{i_\alpha,y}\}\rangle/2$,
with $A_{i_\alpha,x}^2=\id$ by a common projective
dilation~\cite{Halmos1950}.
\phantomsection\label{eq:factors}%
For $L=\sum_x c_x A_{i_\alpha,x}$ with
$\bm c=(c_1,\ldots,c_{m_\alpha})\trans$, the local contributions are
$f_\C(L,\mu^{(\alpha)})=\E_{\mu^{(\alpha)}}|\bm c\trans\eps|$ and
$f_\Q(L,Q^{(\alpha)})=\sqrt{\bm c\trans Q^{(\alpha)}\bm c}$.
We suppress the local variables when clear, writing $f_\tau(L)$
for $\tau\in\{\C,\Q\}$, with $f_\tau(c\id)=|c|$.
\phantomsection\label{eq:z}%
In Eq.~\eqref{eq:bounds}, $\norm{\cdot}_p$ denotes the
$\ell_p$ norm, $q_k=2k/(2k-1)$, and
$\bm z_j^\tau=\bigl(w_{jr}
[f_\tau(D_{jr})\prod_{\alpha<k}
f_\tau(R_{\alpha j})]^{1/k}\bigr)_{r=1}^{d_j}$.

\begin{corollary}\label{cor:common}%
If the first $k-1$ independent parties use identical
coefficient matrices with $c\id$ rows in matching positions,
\phantomsection\label{eq:common-bounds}%
two local variables suffice for each optimization in
Eq.~\eqref{eq:bounds}, with $\mu^{(\alpha)}=\mu$ and
$Q^{(\alpha)}=Q$ for all $\alpha<k$
(see SM, Sec.~A.5).
\end{corollary}

\section{Two classes of constructions}\label{sec:classification}
We now characterize all possible forms of local linear
combinations at $\mathscr A_{i_k}$ that satisfy universal
exclusivity. This characterization yields two classes of
constructions for nonlinear Bell inequalities.

\begin{theorem}\label{thm:classification}%
For each $j\in[n]$, a family $\{D_{jr}\}_{r=1}^{d_j}$ of
nonzero real homogeneous linear combinations is universally
exclusive if and only if one of the following holds.

(i)~$d_j=1$, with arbitrary
$D_{j1}=\sum_{x=1}^{m_k}G^{(j)}_{1x}A_{i_k,x}$.

(ii)~$d_j=2$ and, up to relabeling and
independent nonzero real rescalings,
\phantomsection\label{eq:exclusive-pair}%
$D_{jr}=(A_{i_k,u_j}+rA_{i_k,v_j})/2$,
where $r=\pm1$ and $1\leq u_j<v_j\leq m_k$
(see SM, Sec.~A.6).
\end{theorem}

Thus, each group contains at most two nonzero terms,
while the linear combinations at the first $k-1$ independent
parties remain unrestricted.
If $D_{jr}=c\id\ne0$, then $D_{jr'}=0$ for all $r'\ne r$.
Both forms may coexist in one Bell expression.
We consider them separately.

% ===== Case I =====

\subsection{Case I. Arbitrary linear combinations}\label{sec:caseI}
If $d_j=1$ for all $j\in[n]$, universal exclusivity holds
automatically, allowing arbitrary real coefficient matrices
at all $k$ independent parties.
Set $R_{kj}=D_{j1}$ and $M^{(k)}_{jx}=G^{(j)}_{1x}$.
Absorbing $w_{j1}$ into row $j$ of each matrix reduces
Eq.~\eqref{eq:score} to
\begin{equation}
\gm_{\mathrm I}=\sum_{j=1}^n
\left|\left\langle\bs_j\prod_{\alpha=1}^k R_{\alpha j}
\right\rangle\right|^{1/k}.
\label{eq:single}
\end{equation}

These inequalities can be viewed as extending bipartite
Bell inequalities to general quantum networks.
Each $M^{(\alpha)}$ defines a bipartite Bell expression
\phantomsection\label{inline:bipartite}%
$\gm_\alpha^{\mathrm{bip}}=\sum_{j=1}^n
\langle R_{\alpha j}B_j^{(\alpha)}\rangle$,
where $B_j^{(\alpha)}$ is the second party's observable
for input $j$. In Eq.~\eqref{eq:single}, $\bs_j$ is correlated
with the product of the $k$ local linear combinations
from row $j$.
By appropriately choosing the independent parties and
coefficient matrices, we can recover various existing
network Bell inequalities~\cite{MunshiKumarPan2021,
MunshiPan2022,Sasmal2023Asymmetric,Michalski2026Bilocal,
Xiao2026Unbounded,Tavakoli2017,Hsu2024}
(see SM, Table~S2).

The product bound, given by the geometric mean of the bipartite
bounds~\cite{Tavakoli2017,Xiao2026Unbounded,Hsu2024}, can exceed
the tight bound on $\gm_{\mathrm I}$ from Theorem~\ref{thm:bounds}.

\begin{corollary}\label{cor:product}%
For $\tau\in\{\C,\Q\}$ and arbitrary coefficient matrices
$M^{(1)},\ldots,M^{(k)}$,
$\beta_\tau\leq[\prod_{\alpha=1}^k
b_\tau(M^{(\alpha)})]^{1/k}\equiv U_\tau$.
If $b_\tau(M^{(\alpha)})>0$ for all $\alpha\in[k]$,
equality holds if and only if the $k$ bipartite problems
admit optimal solutions with mutually proportional
local contribution vectors $\bm f_\alpha^\tau$
(see SM, Sec.~B.2).
\end{corollary}

Here $\bm f_\alpha^\tau=(f_\tau(R_{\alpha j}))_{j=1}^n$,
and $b_\tau(M^{(\alpha)})=\max\norm{\bm f_\alpha^\tau}_1$
is the tight bipartite bound, with the maximum taken over the
local variable at
$\mathscr A_{i_\alpha}$~\cite{Cirelson1980}.
By Corollary~\ref{cor:product}, $M^{(1)}=\cdots=M^{(k)}=M$
implies $\beta_\tau=U_\tau=b_\tau(M)$.
For different matrices, $\beta_\tau<U_\tau$ is possible.
Different sets of bipartite Bell expressions can generate
the same network expression. We therefore ask whether
row rescaling can make the product bound tight without
changing $\gm_{\mathrm I}$.

\begin{proposition}\label{prop:scale}%
Dropping identically zero terms from Eq.~\eqref{eq:single}
and reindexing by $[n]$ gives, for $\tau\in\{\C,\Q\}$,
\begin{equation}
\beta_\tau
=\min_{\substack{D_1,\ldots,D_k\\
                   D_1\cdots D_k=I_n}}
\left[\prod_{\alpha=1}^k
b_\tau(D_\alpha M^{(\alpha)})\right]^{1/k},
\label{eq:scaling}
\end{equation}
where $D_1,\ldots,D_k$ are positive diagonal matrices.
The optimal scalings may depend on $\tau$
(see SM, Sec.~B.3).
\end{proposition}

% Declare the two-column table before Case II so it can float to the same page.
\begin{table*}[t]
\caption{MGWM constructions for $j\in J_e$, with $D_{jr}=R_{k,e,r}$.
Here $e_{\alpha j}$ and $s_{\alpha j}$ denote the edge and sign
at $\mathscr A_{i_\alpha}$, with $s_{\alpha j},s,r\in\{\pm1\}$.}
\label{tab:mgwm}
\centering
\small
\renewcommand{\arraystretch}{1.35}
\setlength{\tabcolsep}{4pt}
\begin{ruledtabular}
\begin{tabular}{ccccc}
Case & Measurement graphs
& $R_{\alpha j}$ ($\alpha<k$)
& Pairing rule ($\alpha<k$)
& Size of $W^e$ \\
\hline
(i)
& Only at $\mathscr A_{i_k}$
& $\displaystyle\sum_{x=1}^{m_\alpha}
M^{(\alpha)}_{jx}A_{i_\alpha,x}$
& Arbitrary
& $|J_e|\times2$ \\
(ii)
& May differ across parties
& $R_{\alpha,e_{\alpha j},s_{\alpha j}}$
& $e_{\alpha j},s_{\alpha j}$ chosen independently
& $|J_e|\times2$ \\
(iii)
& Common to all $k$ parties
& $R_{\alpha,e,s}$
& $e_{\alpha j}=e,\ s_{\alpha j}=s$
& $2\times2$ \\
\end{tabular}
\end{ruledtabular}
\end{table*}

\begin{example}\label{ex:hsu}%
Hsu's asymmetric bilocal inequalities~\cite{Hsu2024} combine
a weighted elegant Bell inequality (EBI)~\cite{Gisin2009}
with a tilted CHSH inequality~\cite{CHSH1969,Acin2012}.
For $0<\beta<2$, let
$\kappa_\beta=\sqrt3/(4\sqrt{8+2\beta^2})$.
Hsu showed that the classical product bound
$U_\C=2\sqrt{\kappa_\beta(\beta+2)(4+\beta^2)}$
is unattainable~\cite[Eq.~(20)]{Hsu2024}.
Theorem~\ref{thm:bounds} gives
\phantomsection\label{eq:hsuvalues}%
$\beta_\C=2\sqrt{\kappa_\beta}(\beta^{3/2}+2\sqrt2)<U_\C$,
so $\beta_\C<\gm_{\mathrm I}\leq U_\C$ certifies network
nonlocality.
Two Bell pairs and product measurements at Bob attain
$\beta_\Q=6^{1/4}\sqrt{4+\beta^2}$, exceeding the value
$\sqrt{8+2\beta^2}$ achieved by Hsu's
strategy~\cite[Eq.~(21)]{Hsu2024}.
Separate row scalings recover both tight bounds via
Proposition~\ref{prop:scale}
(see SM, Sec.~B.4).
\end{example}

% ===== Case II =====

\needspace{6\baselineskip}
\subsection{Case II. Sums and differences}\label{sec:caseII}
In each group, take two nonzero homogeneous combinations
$D_{jr}$ ($d_j=2$) as in Theorem~\ref{thm:classification}(ii).
The first $k-1$ independent parties may use arbitrary linear
combinations.
We denote the resulting expression in Eq.~\eqref{eq:score}
by $\gm_{\mathrm{II}}$.
We use measurement graphs and weight matrices (MGWM) to
specify input pairs and weight their sums and differences.

\begin{figure}[!htb]
\centering
\includegraphics[width=.98\columnwidth]{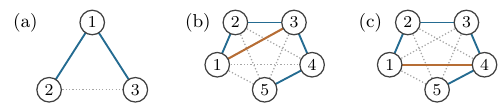}
\caption{Measurement graphs for (a) $m_k=3$ and (b), (c) $m_k=5$.
Solid and dotted edges are active and inactive, respectively.
Only the orange edge changes, from $(1,3)$ in (b) to $(1,4)$ in (c).}
\label{fig:measurement-graphs}
\end{figure}

At $\mathscr A_{i_\alpha}$, the graph has vertex set
$[m_\alpha]$ and each edge $e=(u,v)$ represents
$R_{\alpha,e,s}=(A_{i_\alpha,u}+sA_{i_\alpha,v})/2$,
$s=\pm1$. After relabeling and absorbing scale factors into
the weights, we set \phantomsection\label{eq:pairs}%
$D_{jr}=R_{k,e_j,r}$, $r=\pm1$, with
$e_j=(u_j,v_j)\in E=\{(u,v):1\leq u<v\leq m_k\}$.
Each weight matrix $W^e=(w_{jr})_{j\in J_e,\,r=\pm1}$ has one
row per group in $J_e=\{j\in[n]:e_j=e\}$ and two columns for
the sum and difference, respectively.
For $W=(W^e)_{e\in E}$, the active edge set is
$E_W=\{e\in E:W^e\ne0\}$ (Fig.~\ref{fig:measurement-graphs}).

We examine how the successive restrictions on local
combinations and pairings in Table~\ref{tab:mgwm} simplify
the Bell expression and the convex programs for its tight bounds.

Theorem~\ref{thm:bounds} directly gives both tight bounds
in (i). \phantomsection\label{inline:caseIIii}%
In (ii), all independent parties use sums and
differences. For $e=(u,v)$, the local contributions are
$f_\C(R_{\alpha,e,s})=(1+sQ^{(\alpha)}_{uv})/2$ and
$f_\Q(R_{\alpha,e,s})=\sqrt{(1+sQ^{(\alpha)}_{uv})/2}$.
Classically, $Q^{(\alpha)}=\E_{\mu^{(\alpha)}}[\eps\eps\trans]
\in\setK_{m_\alpha}$, where
$\setK_m=\operatorname{conv}\{\eps\eps\trans:\eps\in\{\pm1\}^m\}$.
In the quantum model, $Q^{(\alpha)}\in\setE_{m_\alpha}$.
Thus, each optimization involves only $k$ correlation matrices
(see SM, Sec.~C.1).

In (iii), all $k$ independent parties share a graph on $[m]$.
Each nonzero row $s$ of $W^e=(w^e_{sr})_{s,r=\pm1}$ defines
one group $j=(e,s)$, with $R_{\alpha j}=R_{\alpha,e,s}$ for
$\alpha<k$, $w_{jr}=w^e_{sr}$, and $\bs_j=\bs_{e,s}$.
Thus $|E_W|\leq n\leq2|E_W|$.
Using all inputs requires $E_W$ to cover $[m]$.
In Eqs.~\eqref{eq:mgwm-score}--\eqref{eq:mgwm-quantum}, we sum
over nonzero rows $(e,s)$ and $r=\pm1$.
The expression $\gm_{\mathrm{II}}$ in Eq.~\eqref{eq:score} reduces to
\begin{equation}
\begin{aligned}
\gm_{m,W}^{(k)}
&=\sum_{e,s,r}w^e_{sr}|T_{e,sr}^{(k)}|^{1/k},\\
T_{e,sr}^{(k)}
&=\left\langle\bs_{e,s}
\left(\prod_{\alpha=1}^{k-1}R_{\alpha,e,s}\right)
R_{k,e,r}\right\rangle.
\end{aligned}
\label{eq:mgwm-score}
\end{equation}
Since the first $k-1$ coefficient matrices coincide,
we may take $Q^{(1)}=\cdots=Q^{(k-1)}=Q$ and $Q^{(k)}=P$
(Theorem~\ref{thm:bounds} and Corollary~\ref{cor:common}).

\begin{corollary}\label{cor:mgwm}%
For $k\geq2$, optimizing over these two
$m\times m$ correlation matrices gives the tight bounds
on Eq.~\eqref{eq:mgwm-score},
\phantomsection\label{inline:mgwm}%
\begin{align}
\beta_\C^{(k)}(m,W)
&=\max_{Q,P\in\setK_m}
\sum_{e,s,r}w^e_{sr}\,
a_{e,s}^{(k-1)/k}b_{e,r}^{1/k},
\label{eq:mgwm-classical}\\
\beta_\Q^{(k)}(m,W)
&=
\begin{aligned}[t]
&\max_{Q,P\in\setE_m}
\sum_{e,s}a_{e,s}^{(k-1)/(2k)}\\
&\quad\times\left[
\sum_r(w^e_{sr})^{q_k}b_{e,r}^{1/(2k-1)}
\right]^{1/q_k},
\end{aligned}
\label{eq:mgwm-quantum}
\end{align}
where $q_k=2k/(2k-1)$ and, for $e=(u,v)$,
$a_{e,s}=(1+sQ_{uv})/2$ and $b_{e,r}=(1+rP_{uv})/2$
(see SM, Sec.~C.2).
\end{corollary}

\begin{corollary}\label{cor:symmetric-weights}%
On the complete graph $K_m$, let
$W^e=\bigl(\begin{smallmatrix}1&\eta\\\eta&1\end{smallmatrix}\bigr)$
for all $e$, with $\eta\geq0$.
Both maxima in Eqs.~\eqref{eq:mgwm-classical}
and~\eqref{eq:mgwm-quantum} are attained at $Q=P=I_m$,
giving \phantomsection\label{eq:symmetric-bounds}%
$\beta_\C^{(k)}(m,\eta)=\binom m2(1+\eta)$ and
$\beta_\Q^{(k)}(m,\eta)
=\sqrt2\binom m2(1+\eta^{q_k})^{1/q_k}$
(see SM, Sec.~C.3).
\end{corollary}

For $m=2$ and $\eta=0$,
\phantomsection\label{inline:two-input}%
Eq.~\eqref{eq:mgwm-score} recovers the two-input,
two-output Bell inequalities for general
networks~\cite{Luo2018Efficient}, bilocal
networks (BRGP)~\cite{Branciard2012}, star
networks~\cite{Tavakoli2014Star}, and linear
chains~\cite{Mukherjee2015Nlocal}.
One off-diagonal weight can reveal nonlocality missed by BRGP
at fixed states and measurements.

\begin{example}\label{ex:bilocal}%
Consider a bilocal network with Alice and Charlie as the
independent parties and two binary measurements per party.
Let $W(t)=\bigl(\begin{smallmatrix}1&t\\0&1\end{smallmatrix}\bigr)$,
$t\in[0,1]$, so that $W(0)=I_2$ recovers BRGP.
Equations~\eqref{eq:mgwm-score} and~\eqref{eq:mgwm-classical}
give the tight classical bound\looseness=-1
\begin{equation}
\begin{aligned}
\gm_t={}&\sqrt{|T_{++}^{(2)}|}
+t\sqrt{|T_{+-}^{(2)}|}
+\sqrt{|T_{--}^{(2)}|}\\
\leq{}&\frac{t+\sqrt{t^2+4}}{2}.
\end{aligned}
\label{eq:bilocal-test}
\end{equation}
The new term $T_{+-}^{(2)}$ shares Alice's linear combination
and Bob's input with $T_{++}^{(2)}$.
Each source distributes a maximally entangled qubit pair
mixed with white noise at visibility $v$.
For fixed measurements, minimizing over all local input and
output relabelings gives $v_{\mathrm c}^{\mathrm{BRGP}}\simeq0.946720$.
The optimal weight $t_*\simeq0.941653$ lowers this threshold to
$v_{\mathrm c}^{\mathrm{MGWM}}\simeq0.856531$
(see SM, Secs.~C.4 and~C.5).
\end{example}
The End Matter presents further applications of MGWM
inequalities and shows how their quantum bounds can
distinguish network topologies.

% ===== Quantum-to-classical bound ratios =====

\section{Quantum-to-classical bound ratios}\label{sec:ratios}
We determine how local linear combinations and their pairings
affect the supremum of $R=\beta_\Q/\beta_\C$ ($\beta_\C>0$).
For the bipartite full-correlation Bell expressions in
Case~I, this supremum is the
real Grothendieck constant $\KG=\sup_{M\ne0}b_\Q(M)/b_\C(M)$,
where $M$ ranges over all nonzero finite real
matrices~\cite{Grothendieck1953,Cirelson1980,Pisier2012}.

\begin{samepage}
\begin{theorem}\label{thm:ratios}%
Fix the number $k\geq2$ of independent parties. Taking the
supremum over all finite input counts and all admissible
coefficient matrices, correlation groups, and weights
(including zero weights in Case~II) gives
\begin{equation}
\sup R=
\begin{cases}
\KG, & \text{Case I},\\[6pt]
\left[(\KG)^{k-1}\sqrt{2}\right]^{1/k},
& \text{Case II(i)},\\[6pt]
\sqrt{2}, & \text{Case II(ii), (iii)}.
\end{cases}
\label{eq:ratios}
\end{equation}
\end{theorem}
For the proof, see SM, Sec.~D.
\end{samepage}

Since $\KG>\sqrt{2}$~\cite{Fishburn1994,Pisier2012},
$\sup R$ in Case~II(i) increases strictly with $k$ to $\KG$.
Case~II(iii) preserves the supremum $\sqrt{2}$ of Case~II(ii)
while requiring only two correlation matrices per model
(Corollary~\ref{cor:mgwm}).
By Corollary~\ref{cor:symmetric-weights}, the
two-input inequality with $W=I_2$
attains $\sqrt{2}$ for every $k$.

% ===== Discussion =====
\runinheading[section]{Discussion}\label{sec:discussion}%
A practical question in applying our design framework is how
to select independent parties in a given network.
Since independent parties share no sources, finding a largest
such set amounts to solving a maximum set packing
problem~\cite{Karp1972Reducibility}, which is NP-hard in
general~\cite{Hazan2006Complexity}.
However, any set of $k\geq2$ independent parties suffices,
provided each remaining party has enough measurement inputs
to implement the selected correlation groups.
We can thus choose among graph-theoretic methods of varying
complexity~\cite{Bomze1999MaximumClique,Luby1986Simple}
based on the network topology, the desired value of $k$,
and the available computational resources.
Examples include the matching and enumeration methods of
Ref.~\cite{Luo2018Efficient} and the leaf-node-based approach
of Ref.~\cite{Xiao2026Unbounded}.

Complex network topologies and the nonconvexity of
network-local correlation sets have long complicated the
systematic construction of network Bell inequalities.
Correlation terms sharing measurement settings need not
attain their maxima simultaneously.
To obtain tight classical and quantum bounds, we impose
universal exclusivity on the last independent party's local
linear combinations.
This condition guarantees a common sign for each deterministic
assignment and is equivalent to pairwise anticommutation for
all binary projective observables.
These properties yield finite-dimensional convex programs
for both bounds.
Each optimizer gives an explicit strategy attaining the
corresponding bound.
Fully characterizing such combinations naturally yields two
classes of constructions for nonlinear Bell inequalities.
Our work lays the groundwork for systematically exploring
the extent to which the structure of a Bell inequality
determines its ability to reveal network nonlocality.

\runinheading[section]{Acknowledgments}%
This work is supported by the National Natural Science Foundation
of China (Grants No.~62571060, No.~62171056, and No.~62220106012).

\noindent\textit{AI Use Disclosure.}
We used ChatGPT (GPT-6.3 Astra, OpenAI) and Gemini 4 Neon
(Google) to assist with checking mathematical derivations,
verifying numerical results, and improving the presentation
of the manuscript. The authors directed these checks,
independently verified all derivations and results, and take
full responsibility for the scientific content.

\setlength{\bibsep}{0pt plus 1.5pt}
\renewcommand{\bibpreamble}{\interlinepenalty=10000\relax}
% ===== References =====

\onecolumngrid % Balance the final bibliography columns before the page break.
% ===== End Matter =====
% The two application pages follow the references.
\clearpage
\onecolumngrid
\phantomsection
\addcontentsline{toc}{section}{End Matter}
\label{sec:end-matter}
\centerline{\bfseries END MATTER}
\begin{inlinefigure}
\includegraphics[width=.99\textwidth]{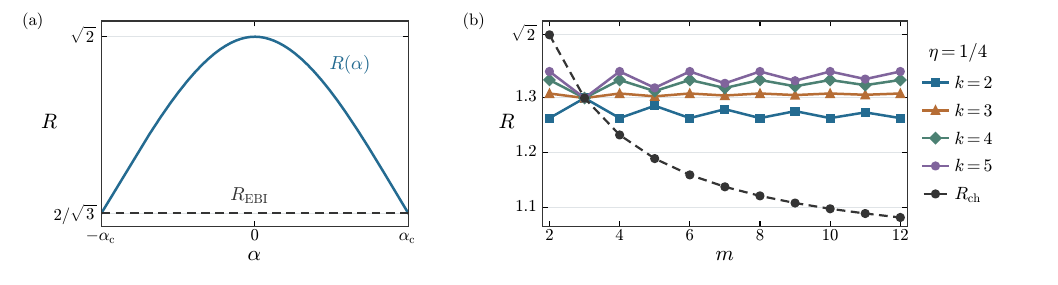}
\caption{Ratios for fixed input counts. (a) In the $(3,4,3)$ bilocal
scenario, the solid curve meets the elegant Bell inequality (EBI)
benchmark at $\pm\alpha_{\mathrm c}$. (b) For $k$ leaves and $m$
inputs per party, the symbols show $R(m,k)$ with off-diagonal
weight $\eta=1/4$ on disjoint pairs. The dashed curve gives the chained ratio.}
\label{fig:qc-ratios}
\end{inlinefigure}
\twocolumngrid

\matterheading{Larger quantum-to-classical bound ratios}\label{sec:em-ratios}%
We compare ratios at fixed topology and input counts.

In the $(3,4,3)$ bilocal scenario, the
standard EBI matrix in Eq.~(15) of Ref.~\cite{Michalski2026Bilocal}
gives $R_{\mathrm{EBI}}=2/\sqrt3$.
For $|\alpha|<\pi/2$, set $W^{(2,3)}=0$ and
\begin{equation}
W^{(1,2)}=W^{(1,3)}
=\begin{pmatrix}1&\tfrac14\sin^2\alpha\\0&\cos\alpha\end{pmatrix}.
\label{eq:em-ebi}
\end{equation}
Bob assigns a distinct input to each of the four rows.
Using the same observable for inputs 2 and 3 at each end
attains the two block optima simultaneously. As Fig.~\ref{fig:qc-ratios}(a) shows,
$R(\alpha)>2/\sqrt3$ for $|\alpha|<\alpha_{\mathrm c}\simeq1.00545$
(see SM, Sec.~E.1).
For $\alpha\ne0$ the first row couples both signs. At $\alpha=0$
the ratio reaches $\sqrt2$ and each row has a single term,
as in Case~I. MGWM also improves on both asymmetric bilocal
families of Sasmal \emph{et al.}~\cite{Sasmal2023Asymmetric}
(see SM, Sec.~E.3).

Next consider a connected network of at least three parties
with bipartite sources. Select all $k\geq2$ leaves as independent
parties. All parties have $m$ inputs and binary outcomes.
The chained construction of Xiao \emph{et al.}~\cite{Xiao2026Unbounded}
gives $R_{\mathrm{ch}}(m)=m\cos[\pi/(2m)]/(m-1)$.
At each leaf, pair consecutive inputs disjointly, reserving the
last three $(a,b,c)$ for a triangle when $m$ is odd. On each
disjoint pair set $w^e_{++}=w^e_{--}=1$ and
$w^e_{+-}=w^e_{-+}=1/4$. On the triangle take
$W^{(a,b)}=W^{(b,c)}=\diag(1,0)$ and $W^{(a,c)}=\diag(0,1)$.
All other weights vanish. These choices give exactly $m$ active
rows for either parity.

Write $R_2=R(2,k)=(4\sqrt2/5)(1+4^{-q_k})^{1/q_k}$.
The triangle gives $R_3=3\sqrt3/4$. Combining components gives
\begin{equation}
R(m,k)=
\begin{cases}
 R_2, & m\text{ even},\\[3pt]
 R_2+\dfrac{16(R_3-R_2)}{5m+1},
 & m\text{ odd}.
\end{cases}
\label{eq:chained-ratio-parity}
\end{equation}
Thus $R(m,k)>R_{\mathrm{ch}}(m)$ for every $m\geq4$
[see Fig.~\ref{fig:qc-ratios}(b) and SM, Sec.~E.2]. These weights give a lower ratio
at $m=2$ and equal ratios at $m=3$. As $m\to\infty$ at fixed $k$,
$R(m,k)\to R_2>1$ while $R_{\mathrm{ch}}(m)\to1$.

\matterheading{Enhanced detection of network nonlocality}\label{sec:em-detection}%
We now fix the network, independent parties, source states
and measurements for both tests in each comparison. Each source distributes
$\rho_h(v)=v|\chi_h\rangle\langle\chi_h|+(1-v)\id_{d_h}/d_h$,
with a common white-noise visibility $v$. Each source contributes a factor $v$ to each full correlator used here,
so $\gm(v)=v^{M/k}\gm(1)$. The threshold for violation is
$v_{\mathrm c}=[\beta_\C/\gm(1)]^{k/M}$ for $\gm(1)>0$.
Here $\gm(1)$ can lie below $\beta_\Q$.

\begin{inlinetable}
\caption{Critical per-source visibilities at fixed measurements
(see SM, Secs.~C.5, E.4, and~E.5).}
\label{tab:fixed-node-thresholds}
\begin{tabular*}{\linewidth}{@{\extracolsep{\fill}}llrr@{}}
\toprule
Network & Reference & $v_{\mathrm c}^{\mathrm{ref}}$ & $v_{\mathrm c}^{\mathrm{MGWM}}$\\
\midrule
Bilocal & BRGP~\cite{Branciard2012} & 0.946720 & \textbf{0.856531}\\
Hybrid star & Luo~\cite{Luo2018Efficient} & 0.829696 & \textbf{0.812252}\\
Six sources & Xiao \emph{et al.}~\cite{Xiao2026Unbounded} & 0.900996 & \textbf{0.874852}\\
\bottomrule
\end{tabular*}
\end{inlinetable}

The first row of Table~\ref{tab:fixed-node-thresholds} compares
the test in Example~\ref{ex:bilocal} at $t=t_*$ with BRGP at $t=0$.
The extra term uses the same input at Bob as the first term.

In the hybrid star of
Ref.~\cite{Luo2018Efficient}, four two-qubit sources each connect a
leaf to an inner party, and a fifth source distributes a four-qubit
GHZ state to the inner parties. Three links carry $|\Phi^+\rangle$
and the fourth carries $\cos\eta|00\rangle+\sin\eta|11\rangle$
with $\eta=\tfrac12\arcsin(1/4)$ before adding noise. The four leaves are
independent.
With two inputs per party, we keep the sole input pair and change
the weights from $I_2$ to
$W=(1,1)\trans\bigl((3/4)^{3/4},(1/4)^{3/4}\bigr)$.
This changes the threshold without changing the observables.

In the six-party network of Xiao \emph{et al.}~\cite{Xiao2026Unbounded},
six sources distribute noisy Bell pairs and each party has four
binary measurements. At the three leaves $A_1,A_3,A_5$, we pair
$(1,3)$ and $(2,4)$ in place of consecutive inputs. We use
$W^{(1,3)}=W^{(2,4)}=I_2$ and no other edges. The same full
conditional distribution then reveals nonlocality below the chained threshold.

\clearpage
\onecolumngrid
\begin{inlinefigure}
\includegraphics[width=.325\textwidth]{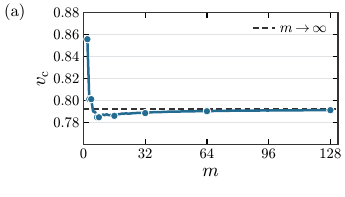}\hfill
\includegraphics[width=.325\textwidth]{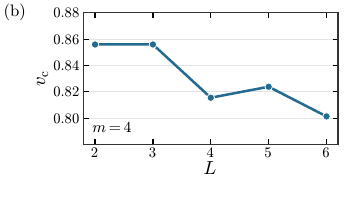}\hfill
\includegraphics[width=.325\textwidth]{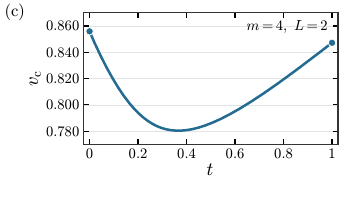}
\caption{Thresholds on $\mathcal N_0$ for four independent parties.
(a) Complete graphs $K_m$ along a nested measurement sequence.
The dashed line marks the large-$m$ limit.
(b) Minimum over graphs with $L$ active edges covering four inputs.
In (a) and (b), active edges carry $\diag(2/3,1)$.
(c) Varying $t$ in Eq.~\eqref{eq:em-tune} on edges $(1,2)$ and
$(3,4)$ at fixed measurements (see SM, Secs.~F.2--F.4).}
\label{fig:k4-thresholds}
\end{inlinefigure}
\twocolumngrid

\matterheading{Multi-input networks with multipartite sources}\label{sec:em-seven}%
Consider the seven-party network $\mathcal N_0$ in
Fig.~\ref{fig:k4-scenario}(a). Three independent sources
distribute three-qubit GHZ states and the fourth distributes
$|\Phi^+\rangle$, each with the white noise specified above.
Select $A_1,\ldots,A_4$ as the independent parties.
They measure single-qubit observables, and $B_1,B_2,C$ measure
products of qubit observables. With $M=k=4$, Eq.~\eqref{eq:mgwm-score} gives
$\gm(v)=v\gm(1)$ and $v_{\mathrm c}=\beta_\C/\gm(1)$
(see SM, Sec.~F.1).

\begin{inlinefigure}
\includegraphics[width=.99\columnwidth]{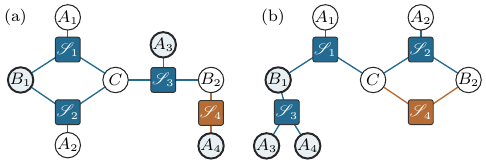}
\caption{Candidate networks (a) $\mathcal N_0$ and (b) $\mathcal N_1$.
Squares denote tripartite (blue) and bipartite (orange) sources.
Thick circles mark $A_3,A_4,B_1$, the parties used to distinguish
the two topologies.}
\label{fig:k4-scenario}
\end{inlinefigure}

\runinheading{Adding inputs}
For $m$ inputs per independent party we use $K_m$ with
$W^e=\diag(2/3,1)$ on every edge. Each remaining party uses
$m(m-1)$ distinct inputs. For an edge $e=(u,w)$ the sum and
difference have lengths $|\cos[(\varphi_u-\varphi_w)/2]|$
and $|\sin[(\varphi_u-\varphi_w)/2]|$, where $\varphi_x$ is the
equatorial phase at input $x$. On the Bell pair, $B_2$ mixes the
two corresponding axes at the fixed angle $\delta=\pi/12$. The measurement sequence retains
all earlier observables as new inputs are added. Its first four
equatorial phases are $0,\pi/2,\pi,3\pi/2$. After $m_0=4,8,16,\ldots$
phases, we append a copy shifted by $\pi/m_0$.

Along this sequence the threshold falls below the two-input value
$0.855914$ for every $m\geq3$ [Fig.~\ref{fig:k4-thresholds}(a)].
The decrease is nonmonotonic. The minimum is $0.784757$ at
$m=7$ and $8$, below the limiting value $0.792235$.

\runinheading{Changing the graph}
Fix the first four inputs, the source states, and all measurements.
For each $L=2,\ldots,6$ we minimize the threshold over graphs
$G$ with $L$ active edges covering all four vertices.
Each remaining party uses $2L$ of its 12 available inputs.

The graph determines both the measured score and the classical
bound $\beta_\C=(2L+\operatorname{MaxCut}(G))/3$
[see SM, Eq.~\textup{\normalfont (F2)}].
The best two- and three-edge graphs both give $0.855914$.
The best four-edge graph gives $0.815468$, below the five-edge
minimum of $0.823810$. With these diagonal weights, $K_4$
gives the lowest value, $0.801269$
[Fig.~\ref{fig:k4-thresholds}(b)].

\runinheading{Tuning the weights}
Keep $m=4$ and the two edges $(1,2)$ and $(3,4)$.
On each edge set
\begin{equation}
W^e(t)=\begin{pmatrix}2/3&t\\t/4&1\end{pmatrix},
\qquad 0\leq t\leq1 .
\label{eq:em-tune}
\end{equation}
Every $t>0$ in this interval improves on $t=0$.
At $t\simeq0.366287$ the threshold reaches
$v_{\mathrm c}\simeq0.780435$ [Fig.~\ref{fig:k4-thresholds}(c)].
With just four inputs and two edges, tuning the weights lowers
the threshold below the complete-graph minimum of $0.784757$
for this measurement sequence. This comparison is restricted to
the stated families of weights.

\runinheading{Distinguishing topologies}
The networks in Fig.~\ref{fig:k4-scenario} have the same
source counts, leaves, and party degrees. Evaluating the
two-input expression with $W=I_2$ on all four
leaves gives the same tight quantum bound $\sqrt2$ for both. To distinguish them, change the selected parties to
$A_3,A_4,B_1$. In $\mathcal N_0$ they receive sources
$\{\mathscr S_3\}$, $\{\mathscr S_4\}$, and
$\{\mathscr S_1,\mathscr S_2\}$, respectively. In $\mathcal N_1$
they all share $\mathscr S_3$.

Give each of these three parties three inputs and each remaining
party four. For both $(1,2)$ and $(1,3)$ use
$W^e=\bigl(\begin{smallmatrix}1&1/3\\0&1\end{smallmatrix}\bigr)$.
Evaluate Eq.~\eqref{eq:mgwm-score} in both networks, with
$A_3,A_4$ using sign $s$ and $B_1$ using sign $r$.
Theorem~\ref{thm:bounds} gives the tight quantum bound on
$\mathcal N_0$. The shared source in $\mathcal N_1$ violates
the independence assumption. Using three pure GHZ
states, a Bell pair and binary projective measurements on
$\mathcal N_1$, we obtain
\begin{equation}
\gm(\mathcal N_1)\simeq3.24482
>\beta_\Q(\mathcal N_0)\simeq3.14807 .
\label{eq:em-distinguish}
\end{equation}
The left side is the score of one strategy on $\mathcal N_1$.
A score above the bound on the right rules out $\mathcal N_0$
(see SM, Sec.~F.5).

\end{document}

\microtypesetup{activate=false}
\title{Supplemental Material for\texorpdfstring{\\}{ }
``A systematic framework for constructing explicit Bell inequalities in general quantum networks''}
% ===== Authors =====
\author{Yanning Jia}
\affiliation{School of Mathematical Sciences, Beijing University of Posts and Telecommunications, Beijing, China}
\affiliation{Key Laboratory of Mathematics and Information Networks, Beijing University of Posts and Telecommunications, Ministry of Education, Beijing, China}
\affiliation{State Key Laboratory of Networking and Switching Technology, Beijing University of Posts and Telecommunications, Beijing, China}
\author{Mengyan Li}
\affiliation{School of Mathematical Sciences, Beijing University of Posts and Telecommunications, Beijing, China}
\affiliation{Key Laboratory of Mathematics and Information Networks, Beijing University of Posts and Telecommunications, Ministry of Education, Beijing, China}
\affiliation{State Key Laboratory of Networking and Switching Technology, Beijing University of Posts and Telecommunications, Beijing, China}
\author{Fenzhuo Guo}
\email{gfenzhuo@bupt.edu.cn}
\affiliation{School of Mathematical Sciences, Beijing University of Posts and Telecommunications, Beijing, China}
\affiliation{Key Laboratory of Mathematics and Information Networks, Beijing University of Posts and Telecommunications, Ministry of Education, Beijing, China}
\affiliation{State Key Laboratory of Networking and Switching Technology, Beijing University of Posts and Telecommunications, Beijing, China}
\author{Haifeng Dong}
\affiliation{School of Instrumentation Science and Opto-Electronics Engineering, Beihang University, Beijing, China}
\author{Fei Gao}
\affiliation{State Key Laboratory of Networking and Switching Technology, Beijing University of Posts and Telecommunications, Beijing, China}

\maketitle
\microtypesetup{activate=true}
\setcounter{secnumdepth}{2}
\renewcommand{\thesection}{\Alph{section}}
\renewcommand{\thesubsection}{\thesection.\arabic{subsection}}
\makeatletter
\renewcommand{\p@subsection}{}
\renewcommand{\subsection}{%
  \@startsection{subsection}{2}{\z@}{-12pt plus -2pt minus -2pt}%
    {5pt plus 1pt minus 1pt}{\normalfont\normalsize\bfseries\raggedright}}
\makeatother
\counterwithin*{equation}{section}
\renewcommand{\theequation}{\thesection\arabic{equation}}
\renewcommand{\theHequation}{\thesection.\arabic{equation}}
\renewcommand{\thetable}{S\arabic{table}}
\renewcommand{\thefigure}{S\arabic{figure}}
\raggedbottom
\begingroup
\small
\noindent
Table~\ref{tab:notation} summarizes the notation.
Sections~\ref{sm:A}--\ref{sm:D} derive the tight bounds and the
suprema of their ratios. Sections~\ref{sm:E} and~\ref{sm:F} compare inequalities
and derive the visibility thresholds and topology test in the End Matter.

\noindent\emph{Named results and unlettered equations refer to the main text.
References are numbered separately.}

\pdfbookmark[1]{Notation and index conventions}{sm-notation}
\begin{inlinetable}
\caption{Summary of the main notation used in the main text and Supplemental Material.}
\label{tab:notation}
\fontsize{8.5}{10.1}\selectfont
\setlength{\tabcolsep}{4pt}
\renewcommand{\arraystretch}{1}
\begin{tabular}{@{}p{.21\linewidth}@{\hspace{.02\linewidth}}p{.77\linewidth}@{}}
\toprule
\textbf{Symbol} & \textbf{Meaning}\\
\midrule
\multicolumn{2}{@{}l}{\textbf{Network scenario}}\\
$[n]$ & The set $\{1,\ldots,n\}$.\\
$N,M$ & Numbers of parties and independent sources, respectively.\\
$\mathscr A_i,\mathscr S_h$ & Party $i$ and source $h$.\\
$\mathbf S_i,\mathcal V_h$ & Sources incident on $\mathscr A_i$ and indices of the parties receiving systems from $\mathscr S_h$.\\
$\mathcal I,\Ic$ & Index sets of the selected independent parties and the remaining parties.\\
$k$ & Number of selected independent parties, $k=|\mathcal I|\geq2$.\\
$i_\alpha,\ell$ & Index of the $\alpha$th independent party and an index in $\Ic$, respectively.\\
$m_\alpha,n_\ell$ & Numbers of measurement inputs at $\mathscr A_{i_\alpha}$ and $\mathscr A_\ell$.\\
$A_{i_\alpha,x},B_{\ell,x}$ & Binary observables for input $x$ at $\mathscr A_{i_\alpha}$ and $\mathscr A_\ell$.\\
\midrule
\multicolumn{2}{@{}l}{\textbf{General construction and tight bounds}}\\
$n,d_j$ & Number of correlation groups and number of terms in group $j$.\\
$j,r$ & Group index $j\in[n]$ and term index $r\in[d_j]$ within that group.\\
$M^{(\alpha)},G^{(j)}$ & Coefficient matrices at $\mathscr A_{i_\alpha}$ for $\alpha<k$ and at $\mathscr A_{i_k}$ for group $j$.\\
$R_{\alpha j},D_{jr}$ & Local combinations from row $j$ of $M^{(\alpha)}$ and row $r$ of $G^{(j)}$. Either may be $c\id$.\\
$\bs_j,X_j$ & Product $\bs_j=\prod_{\ell\in\Ic}B_{\ell,x_\ell(j)}$ and shared factor $X_j=\bs_j\prod_{\alpha<k}R_{\alpha j}$.\\
$T_{jr},w_{jr}$ & Correlator $\langle X_jD_{jr}\rangle$ and its nonnegative weight.\\
$\gm,\beta_\C,\beta_\Q$ & Network Bell expression and its tight classical and quantum bounds.\\
$\tau\in\{\C,\Q\}$ & Classical ($\C$) or quantum ($\Q$) model.\\
$\mu^{(\alpha)},Q^{(\alpha)}$ & Distribution of sign assignments $\eps$ and measurement correlation matrix at $\mathscr A_{i_\alpha}$.\\
$\mathcal P_m,\setK_m,\setE_m$ & Probability simplex on $\{\pm1\}^m$ and sets of classical and quantum correlation matrices.\\
$f_\tau(L)$ & Local contribution of $L$ in model $\tau$, with the local variable implicit.\\
$\bm z_j^\tau$ & Vector of weighted contributions to group $j$ in model $\tau$.\\
$q_k$ & Exponent $2k/(2k-1)$ of the norm in the quantum objective.\\
$b_\tau(M),U_\tau$ & Tight bipartite bound for coefficient matrix $M$ and product upper bound in Case~I.\\
$R$ & Quantum-to-classical bound ratio $\beta_\Q/\beta_\C$ for $\beta_\C>0$.\\
\midrule
\multicolumn{2}{@{}l}{\textbf{Measurement graphs and weight matrices (MGWM)}}\\
$e=(u,v)$ & Edge joining measurement inputs $u$ and $v$.\\
$s,r\in\{\pm1\}$ & Signs selecting the sum ($+1$) or difference ($-1$).\\
$R_{\alpha,e,s}$ & Local combination $(A_{i_\alpha,u}+sA_{i_\alpha,v})/2$ on edge $e$.\\
$J_e$ & Set $\{j\in[n]:e_j=e\}$ of groups using edge $e$ at the last independent party.\\
$W^e,W$ & Weight matrix for edge $e$ and the indexed family $(W^e)_{e\in E}$.\\
$E,E_W$ & Candidate edges at the last independent party and active edges $\{e\in E:W^e\ne0\}$.\\
$w^e_{sr}$ & Entry in row $s$, column $r$ of $W^e$ in Case~II(iii). Unused rows are zero.\\
$\bs_{e,s},T_{e,sr}^{(k)}$ & Product $\bs_j$ of the remaining parties' observables and correlator $T_{jr}$ for $j=(e,s)$.\\
$Q,P$ & Common matrix of the first $k-1$ independent parties and the last party's matrix in Case~II(iii).\\
$v,v_{\mathrm c}$ & White-noise visibility of each source and critical visibility for violation.\\
\bottomrule
\end{tabular}
\par\smallskip
\small\raggedright
\noindent\textit{Notation conventions.}---%
In Case~II, $+$ and $-$ in subscripts denote $+1$ and $-1$. For $m=2$ we omit the unique edge index $e$.
In Case~II(iii), each nonzero row $s$ of $W^e$ labels one group $j=(e,s)$, with
\par\smallskip
\centering
$
 R_{\alpha j}=R_{\alpha,e,s}\ (\alpha<k),\qquad
 D_{jr}=R_{k,e,r},\qquad w_{jr}=w^e_{sr},\qquad
 \bs_j=\bs_{e,s},\qquad T_{jr}=T_{e,sr}^{(k)}.
$
\end{inlinetable}
\endgroup
\clearpage
% ===== Section A =====
\section{Universal exclusivity and tight bounds}
\label{sm:A}

\noindent\textit{Proof strategy for Theorem~1.}---%
In Eq.~\textup{\normalfont (2)}, all terms in group $j$ share $X_j$.
The remaining parties can choose their measurements according to $j$,
but cannot adapt them to $r$. Moreover, an independent party must use
the same observable whenever an input recurs across groups. To prove
tightness we must respect both constraints in a single network strategy.

We first fix one local variable $\xi_\alpha$ per independent party,
shared by all its rows. Classically this is the distribution
$\mu^{(\alpha)}$ of a deterministic response table. Quantum mechanically
it is the Gram matrix $Q^{(\alpha)}$ of the local measurements.
For $\xi=(\xi_1,\ldots,\xi_k)$ write the two objectives in
Eq.~\textup{\normalfont (4)} as
\[
 F_\C(\xi)=\sum_j\|\bm z_j^\C(\xi)\|_1,\quad
 \xi\in\Xi_\C=\prod_{\alpha=1}^k\mathcal P_{m_\alpha},
 \qquad
 F_\Q(\xi)=\sum_j\|\bm z_j^\Q(\xi)\|_{q_k},\quad
 \xi\in\Xi_\Q=\prod_{\alpha=1}^k\setE_{m_\alpha}.
\]
Here $z_{jr}^\tau(\xi)=w_{jr}[f_\tau(D_{jr},\xi_k)
\prod_{\alpha<k}f_\tau(R_{\alpha j},\xi_\alpha)]^{1/k}$, with the
{local contributions} defined in the main text.

We prove a stronger statement than equality of the optimized values.
For \emph{every} feasible $\xi$, $F_\tau(\xi)$ is the largest score
compatible with that tuple. In Secs.~\ref{sm:A2} and~\ref{sm:A3}
we first extract $\xi$ from an arbitrary strategy and bound its score
by $F_\tau(\xi)$. We then start from any prescribed $\xi$ and construct
a strategy attaining every group contribution simultaneously.
Universal exclusivity supplies a common sign in the classical model
and orthogonal directions in the quantum model. Only after this
construction do we maximize over $\xi$ in Sec.~\ref{sm:A4}.

\subsection{Universal exclusivity (Definition~1 and Lemma~1)}
\label{sm:A1}

\noindent\textit{Scope of the definition.}---%
Fix a group $j$. For \emph{each} deterministic assignment $\eps$
at $\mathscr A_{i_k}$, at most one $D_{jr}(\eps)$ may be nonzero.
This includes assignments of zero probability in a particular model.
The active row can depend on $\eps$. For example, the half-sum and half-difference
of two signs are nonzero on complementary sets of assignments.
Both can therefore have positive mean absolute value.
The condition imposes no restriction across different groups.

\noindent\textit{Common sign in part (i).}---%
Set $s_j(\eps)=\sgn[\sum_r D_{jr}(\eps)]$, with $\sgn(0)=1$.
This is the sign of the unique nonzero entry whenever one exists,
so $s_j(\eps)D_{jr}(\eps)=|D_{jr}(\eps)|$ for every $r$.
The converse fails, since two identical nonzero rows have a common sign.

\noindent\textit{Anticommutation in part (ii).}---%
Let $g,h$ be the rows of $G^{(j)}$ indexed by $r\ne r'$. Set $P=(g\cdot\eps)(h\cdot\eps)$.
On the sign cube, $P$ contains only a constant and the monomials
$\epsilon_x\epsilon_y$ with $x<y$. Averaging $P$ and
$P\epsilon_x\epsilon_y$ over independent fair signs extracts their
respective coefficients. Hence $P$ vanishes identically if and only if
\begin{equation}
 g\cdot h=0,\qquad g_xh_y+g_yh_x=0\quad(x\ne y).
 \label{eq:sm-row-conditions}
\end{equation}
For binary projective observables $A_x=A_{i_k,x}$, we have $A_x^2=\id$, so
\[
 \{D_{jr},D_{jr'}\}=2(g\cdot h)\id+
 \sum_{x<y}(g_xh_y+g_yh_x)\{A_x,A_y\}.
\]
Equation~\eqref{eq:sm-row-conditions} makes this vanish for every
choice of the observables. Conversely,
taking $A_x=\epsilon_x Z$ with the Pauli matrix $Z$ gives
$\{D_{jr},D_{jr'}\}=2P\id$. A row $c\id$ evaluates to $c$ on every
assignment and satisfies $\{c\id,D\}=2cD$. Hence it forces all other
rows in its group to vanish when $c\ne0$ and imposes no restriction
when $c=0$. This proves Lemma~1.

\subsection{Tight classical bound (Theorem~1)}
\label{sm:A2}

\noindent\textit{From a classical strategy to a feasible tuple.}---%
Given $\Lambda_i$, party $i=i_\alpha$ samples an output table
$(d_x)_{x=1}^{m_\alpha}$ with probability
$\prod_x p_i(d_x|x,\Lambda_i)$ and returns $d_x$ on input $x$.
This realizes Eq.~\textup{\normalfont (1)}. Write $\mu^{(\alpha)}$ for the
law of $\eps_\alpha=((-1)^{d_x})_x$ at party $i_\alpha$, reserving
$\mu_h$ for the measure at source $\mathscr S_h$. The sign strings
are independent because the selected parties have disjoint sources
and use independent private randomness. Let $\overline{\mathcal B}_j$ be the product of
the other parties' conditional mean signs given the source variables.
This product can depend on the same sources as the independent parties.
We therefore use $|\overline{\mathcal B}_j|\leq1$ before factoring the expectation,
\begin{equation}
 \begin{aligned}
 |T_{jr}|
 &=\left|\E\left[\overline{\mathcal B}_j
             \left(\prod_{\alpha<k}R_{\alpha j}\right)D_{jr}\right]\right|
 \leq \E\left[\left(\prod_{\alpha<k}|R_{\alpha j}|\right)|D_{jr}|\right]\\
 &=\left[\prod_{\alpha<k} f_\C(R_{\alpha j},\mu^{(\alpha)})\right]
 f_\C(D_{jr},\mu^{(k)}).
 \end{aligned}
 \label{eq:sm-classical}
\end{equation}
Taking the $k$th roots and summing with the weights $w_{jr}$
gives $\gm\leq F_\C(\xi)$. To achieve equality it suffices to
compensate the signs of the local factors using only the source
variables and group input available at each remaining party.

\smallskip
\noindent\textit{From a feasible tuple to a classical strategy.}---%
Fix any $\xi\in\Xi_\C$. To make each sign available where it is
needed, we distribute the corresponding response table through a
source already present in the network.
For each $i_\alpha$ choose one incident source and one other
recipient $\pi(\alpha)$ of that source. The selected sources are
distinct and $\pi(\alpha)\in\Ic$, although several choices may
give the same recipient. The source sends a sample
$\eps_\alpha\sim\mu^{(\alpha)}$ to both parties. On input $x$,
$i_\alpha$ outputs the sign $\epsilon_{\alpha,x}$.

Set $s_{\alpha j}=\sgn R_{\alpha j}(\eps_\alpha)$ for $\alpha<k$
and $s_{kj}=s_j(\eps_k)$ from Sec.~\ref{sm:A1}.
On input $x_\ell(j)$, party $\ell\in\Ic$ outputs
$\prod_{\alpha:\pi(\alpha)=\ell}s_{\alpha j}$, with empty product one.
For each realization of the tables, the product of these outputs
is $\bs_j=\prod_{\alpha=1}^k s_{\alpha j}$. Hence
\[
 \bs_j\left(\prod_{\alpha<k}R_{\alpha j}\right)D_{jr}
 =\left(\prod_{\alpha<k}|R_{\alpha j}|\right)|D_{jr}|
 \qquad\text{for all }j,r .
\]
The common sign $s_{kj}$ works for every $r$ in a group.
Distinct inputs $x_\ell(j)$ let each remaining party implement
all groups with one response function. Averaging gives equality
in Eq.~\eqref{eq:sm-classical} for every term, hence $\gm=F_\C(\xi)$.

\subsection{Tight quantum bound (Theorem~1)}
\label{sm:A3}

\noindent\textit{From a quantum strategy to a feasible tuple.}---%
For each binary POVM at an independent party, the associated
observable $A_x$ is a Hermitian contraction. Use one ancilla qubit
in $|0\rangle$ for all inputs and set
$\widetilde A_x=A_x\otimes Z+(\id-A_x^2)^{1/2}\otimes X$~\cite{Halmos1950}.
The two system factors commute and $X,Z$ anticommute, so
$\widetilde A_x^2=\id$. Taking the ancilla expectation recovers
$A_x$ and preserves every measured correlator. We henceforth use
projective observables at the independent parties.

For a purification $\ketpsi$, the unit vectors $A_x\ketpsi$ have
Gram matrix $Q_{xy}=\langle\{A_x,A_y\}\rangle/2$ in the real inner
product $(u,v)_{\mathbb R}=\operatorname{Re}\langle u|v\rangle$.
Thus $Q\in\setE_m$ and $\norm{L\ketpsi}^2=\bm c\trans Q\bm c
=f_\Q(L,Q)^2$ for $L=\sum_x c_xA_x$. A row $c\id$ has norm $|c|$.
Repeating this at each independent party gives $\xi\in\Xi_\Q$.

\smallskip
\noindent\textit{A joint bound for each correlation group.}---%
Fix $j$ and write $a_\alpha=f_\Q(R_{\alpha j})$ for $\alpha<k$,
$a=\prod_{\alpha<k}a_\alpha$, and $b_r=f_\Q(D_{jr})$.
Set $u=X_j\ketpsi$ and $v_r=D_{jr}\ketpsi$.
Operators at different parties commute, so $(v_r,u)_{\mathbb R}=T_{jr}$.
Bounding these inner products separately would ignore that the
same vector $u$ occurs in all of them. Instead we bound its total
squared projection onto the directions specified by the $v_r$.
Lemma~1 implies
$(v_r,v_{r'})_{\mathbb R}=\langle\{D_{jr},D_{jr'}\}\rangle/2=0$
for $r\ne r'$. The nonzero vectors $v_r/b_r$ are orthonormal.
Bessel's inequality gives
\begin{equation}
 \sum_{r:b_r>0}\frac{|T_{jr}|^2}{b_r^2}
 \leq \norm{u}^2
 =\left\langle\bs_j^2\prod_{\alpha<k}R_{\alpha j}^2\right\rangle
 \leq \left\langle\prod_{\alpha<k}R_{\alpha j}^2\right\rangle
 =\prod_{\alpha<k}\langle R_{\alpha j}^2\rangle=a^2 .
 \label{eq:sm-projection}
\end{equation}
The second inequality uses $\bs_j^2\preceq\id$. The final equality
holds because each source reaches at most one independent party,
so their reduced state is a product.

Write $t_{jr}=|T_{jr}|/(ab_r)$ when $ab_r>0$ and $t_{jr}=0$
otherwise. In the latter case either $u$ or $v_r$ vanishes.
Equation~\eqref{eq:sm-projection} gives $\sum_r t_{jr}^2\leq1$.
The score uses $k$th roots, so the vector with entries $t_{jr}^{1/k}$
has $\ell_{2k}$ norm at most one. Its dual norm explains the exponent
$q_k=2k/(2k-1)$ in the quantum objective.
With $z_r=z_{jr}^{\Q}=w_{jr}(ab_r)^{1/k}$, H\"older's inequality gives
\begin{equation}
 \sum_r w_{jr}|T_{jr}|^{1/k}
 =\sum_r z_r t_{jr}^{1/k}
 \leq \norm{\bm z_j^\Q}_{q_k}
       \left(\sum_r t_{jr}^2\right)^{1/(2k)}
 \leq \norm{\bm z_j^\Q}_{q_k}.
 \label{eq:sm-group}
\end{equation}
Summing over $j$ gives $\gm\leq F_\Q(\xi)$.
For $\bm z_j^\Q\ne0$, equality in both steps of
Eq.~\eqref{eq:sm-group} holds exactly when
\begin{equation}
 t_{jr}^2=z_r^{q_k}\Big/\sum_l z_l^{q_k}.
 \label{eq:sm-allocation}
\end{equation}
This specifies the optimal projections for each group. It remains
to realize them with a common set of source states and local
observables. A group with $\bm z_j^\Q=0$ contributes zero.

\smallskip
\noindent\textit{Measurements at the independent parties.}---%
Fix any $\xi\in\Xi_\Q$. Our construction of the projections in
Eq.~\eqref{eq:sm-allocation} uses normalized nonzero rows as binary observables.
The norm identity for $L\ketpsi$ alone does not ensure this.
We enforce the operator identity $L^2=f_\Q(L,Q)^2\id$ for
\emph{all} rows at once using a Clifford representation of the vector model
for bipartite correlations~\cite{Cirelson1980,Tsirelson1987}.
For each prescribed $Q$ choose real unit vectors
$\bm v_x\in\mathbb R^d$ with Gram matrix $Q$, where $d=\operatorname{rank}Q$.
Put $h=\lceil d/2\rceil$
and take the first $d$ of the following $2h$ Pauli products,
\[
 \gamma_{2l-1}=Z^{\otimes(l-1)}\otimes X\otimes\id^{\otimes(h-l)},
 \qquad
 \gamma_{2l}=Z^{\otimes(l-1)}\otimes Y\otimes\id^{\otimes(h-l)},
 \qquad 1\leq l\leq h.
\]
Two different products anticommute at exactly one tensor factor.
They square to the identity. Hence
$\Gamma(\bm v)=\sum_{l=1}^d v_l\gamma_l$ satisfies
$\{\Gamma(\bm v),\Gamma(\bm w)\}=2(\bm v\cdot\bm w)\id$.
Taking $A_x=\Gamma(\bm v_x)$ realizes $Q$ on any state. Since
$L=\Gamma(\sum_x c_x\bm v_x)$, the required square identity follows.
It also holds for $L=c\id$. All groups use this one list of
observables at each independent party.

\smallskip
\noindent\textit{Source states.}---%
For each $\alpha$ choose a source and a partner $\pi(\alpha)$ as in
Sec.~\ref{sm:A2}. The representation of $Q^{(\alpha)}$ above acts
on $h_\alpha=\lceil\operatorname{rank}(Q^{(\alpha)})/2\rceil$ qubits.
The selected source sends a maximally entangled pair to $i_\alpha$
and $\pi(\alpha)$. All other systems are in a fixed product state, so
the network state is
\[
 |\Psi_\xi\rangle=
 \bigotimes_{\alpha=1}^k
 |\Phi_{2^{h_\alpha}}\rangle_{i_\alpha,\pi(\alpha)}
 \otimes |0\rangle_{\mathrm{unused}},\qquad
 |\Phi_D\rangle=\frac{1}{\sqrt D}\sum_{l=1}^D |l\rangle|l\rangle .
\]
The sources are distinct even when several pairs share a partner.
Party $i_\alpha$ measures $A_{i_\alpha,x}=\Gamma_\alpha(\bm v_{\alpha x})$
on its half of the pair, using the vectors for $Q^{(\alpha)}$.

\smallskip
\noindent\textit{One measurement per group at each remaining party.}---%
If $\bm z_j^\Q\ne0$, take the nonnegative square roots
$t_{jr}$ in Eq.~\eqref{eq:sm-allocation} and define
\[
 U_{\alpha j}=R_{\alpha j}/a_\alpha\quad(\alpha<k),\qquad
 U_{kj}=\sum_{r:b_r>0}t_{jr}D_{jr}/b_r .
\]
The single observable $U_{kj}$ combines all the directions for
group $j$ with the coefficients that give equality in H\"older's inequality.
Each $U_{\alpha j}$ is Hermitian and squares to $\id$.
For $U_{kj}$ the cross terms vanish by anticommutation, and
the diagonal terms sum to $\id$ by Eq.~\eqref{eq:sm-allocation}.
On input $x_\ell(j)$, party $\ell\in\Ic$ measures the factors
separately and multiplies their outcomes. The resulting observable is
\[
 B_{\ell,x_\ell(j)}=\bigotimes_{\alpha:\pi(\alpha)=\ell} U_{\alpha j}\trans ,
\]
where the transpose is in the Schmidt basis. We use identities on
unused systems and interpret an empty product as the identity.
If $\bm z_j^\Q=0$, the group's score vanishes for the chosen
Gram matrices, so we use identities throughout $\Ic$.
For either $O_{i,x}=A_{i,x}$ or $O_{i,x}=B_{i,x}$, the measurement
projectors are $E_{i,a|x}=[\id+(-1)^a O_{i,x}]/2$ for $a=0,1$.

\smallskip
\noindent\textit{Simultaneous attainment.}---%
For a group with $\bm z_j^\Q\ne0$, each pair contributes
$\langle\Phi_D|M\otimes U\trans|\Phi_D\rangle=\Tr(MU)/D$.
For $\alpha<k$ this equals $a_\alpha$ since
$R_{\alpha j}U_{\alpha j}=a_\alpha\id$. For the last pair, cyclicity
of the trace and anticommutation give $\Tr(D_{jr}D_{jr'})=0$ for
$r\ne r'$, while $D_{jr}^2=b_r^2\id$. Its contribution is
$b_rt_{jr}$. Multiplying the pair contributions gives $T_{jr}=ab_rt_{jr}$.
Thus $\sum_r t_{jr}^2=1$ saturates Eq.~\eqref{eq:sm-projection},
and Eq.~\eqref{eq:sm-allocation} saturates Eq.~\eqref{eq:sm-group}.
The sources and the independent parties' observables depend only on
$\xi$. The remaining parties can implement all group measurements
because their inputs distinguish the groups. Hence this single
strategy achieves $\gm=F_\Q(\xi)$.
Even a multipartite source need only entangle two recipients, and
each recipient can multiply outcomes of separate measurements.
The optimum is over states compatible with the topology and need
not be attained for prescribed source states.

\subsection{Attainment and convexity (Theorem~1)}
\label{sm:A4}

\noindent\textit{Why maximizing gives the tight bound.}---%
Let $\mathcal R_\tau(\xi)$ denote the network strategies inducing
$\xi$ in the representation used above. Sections~\ref{sm:A2}
and~\ref{sm:A3} show that every strategy admits such a representation
without changing its score. For each feasible $\xi$, they also
exhibit a strategy in $\mathcal R_\tau(\xi)$ that reaches the
upper bound $F_\tau(\xi)$. Thus, for $\tau\in\{\C,\Q\}$,
\[
 \beta_\tau
 =\max_{\xi\in\Xi_\tau}\ \underbrace{\max_{\sigma\in\mathcal R_\tau(\xi)}
 \gm(\sigma)}_{F_\tau(\xi)}
 =\max_{\xi\in\Xi_\tau}F_\tau(\xi).
\]
The outer maximum exists because $F_\tau$ is continuous and
$\Xi_\tau$ is compact. Inserting any maximizing tuple into the
corresponding construction yields an optimal network strategy.

\noindent\textit{Why the programs are convex.}---%
The probability simplexes and the sets $\setE_m$ are compact and
convex. For $\setE_m$, boundedness follows from the $2\times2$
principal minors, which give $|Q_{xy}|\leq1$.

Each $z_{jr}^\C$ is a nonnegative weight times the geometric mean
of $k$ nonnegative affine functions of the distributions, hence
jointly concave. In the quantum case each $f_\Q^2$ is affine in its
local matrix. Since $q_k/(2k)=1/(2k-1)$, $(z_{jr}^\Q)^{q_k}$ is
$w_{jr}^{q_k}$ times the geometric mean of the $k$ squared factors
and $k-1$ copies of $1$, so it too is concave. Summing over $r$
and applying the increasing concave power
$1/q_k$ gives a concave function of the local matrices. Summing over $j$ proves joint
concavity in both models. Each party contributes only $2^{m_\alpha}$
probabilities or an $m_\alpha\times m_\alpha$ real symmetric matrix.
Thus both optimizations are finite dimensional even without a
prescribed bound on the Hilbert space dimensions.

\subsection{Identical coefficient matrices (Corollary~1)}
\label{sm:A5}

With identical coefficient matrices and $c\id$ rows in matching positions,
permuting the first $k-1$ local variables leaves either objective
in Eq.~\textup{\normalfont (4)} unchanged. Average an optimal tuple
over these permutations. By Sec.~\ref{sm:A4} the average is feasible
and its score is at least the average score, hence optimal.
The first $k-1$ entries now coincide, with
$\mu=(k-1)^{-1}\sum_{\alpha<k}\mu^{(\alpha)}$ or
$Q=(k-1)^{-1}\sum_{\alpha<k}Q^{(\alpha)}$.
Only this average and the unchanged last variable are needed. In the
classical strategy the first $k-1$ selected sources still sample
independently from $\mu$.

\subsection{Classification of universally exclusive rows (Theorem~2)}
\label{sm:A6}

Delete zero rows. A row $c\id\ne0$ must stand alone by
Sec.~\ref{sm:A1}, so consider homogeneous rows.
Take two nonzero exclusive rows $g,h$ and choose $u$ with $g_u\ne0$.
By Eq.~\eqref{eq:sm-row-conditions}, $h_y=-\rho g_y$ for $y\ne u$,
where $\rho=h_u/g_u$ is nonzero because $h\ne0$. For distinct
$x,y\ne u$ the same condition now reads $-2\rho g_xg_y=0$, so
at most one further entry $g_v$ is nonzero. Orthogonality gives
$g_u^2=\sum_{y\ne u}g_y^2$, forcing such a $v$ to exist and
$g_v=\pm g_u$. The rows therefore give a sum and a difference,
up to scaling and order. Every row exclusive with $g$ is proportional
to $h$, so a third row orthogonal to both would vanish.

Conversely, a single row is unrestricted, and
$(\epsilon_u+\epsilon_v)(\epsilon_u-\epsilon_v)=0$ for every assignment.
Independent nonzero rescalings preserve this identity. Writing
$D_{jr}=c_r(A_{i_k,u}+rA_{i_k,v})/2$ for $r=\pm1$, we can absorb
$|c_r|^{1/k}$ into $w_{jr}$ in Eq.~\textup{\normalfont (3)}.
The two forms can coexist in one expression because the argument
applies separately to each group.

% ===== Section B =====
\section{Case I. Arbitrary linear combinations}\label{sm:B}

\subsection{Coefficient matrices for existing network inequalities}
\label{sm:B1}

In the convention of {Case~I}, rows index
correlation groups and columns index the independent party's inputs.
Table~\ref{tab:recovery} gives the corresponding matrices for the
expressions in the main text. We identify expressions up to overall
normalization, input and outcome relabelings, and row signs, which
drop out of Eq.~\textup{\normalfont (5)}. Tightness here refers to
the measurement model of the main text. Each remaining party can
choose a separate binary measurement for every group. A restriction
to compatible measurements at the central party would require a
separate attainability argument.

Let $d_m=2^{m-1}$ and choose one representative of each opposite
pair in $\{\pm1\}^m$ as a row of $H_m\in\mathbb R^{d_m\times m}$.
The chained matrix $C_m$ acts by
$(C_m a)_j=a_j+a_{j+1}$ with $a_{m+1}=-a_1$~\cite{Braunstein1990}.
For the row-orthogonal, column-normalized (ROCN) matrix $h$~\cite{MichalskiROCN},
the rows are nonzero and mutually orthogonal and each column has
unit Euclidean norm. The transpose in the last row of the table
converts the leaf-input index into a column index.

\begin{inlinetable}
\caption{Case~I realizations of Eq.~\textup{\normalfont (5)}.
For bilocal networks the ordered independent parties are Alice and
Charlie. In the last row $L_\alpha$ is the bipartite coefficient
matrix for leaf $i_\alpha$, with leaf inputs indexing its rows.}
\label{tab:recovery}
\setlength{\tabcolsep}{4pt}
\begin{tabular*}{\linewidth}{@{\extracolsep{\fill}}llll@{}}
\toprule
Reference & Network & Independent parties & Coefficients in our convention\\
\midrule
Munshi \emph{et al.}~\cite{MunshiKumarPan2021}
 & Star & All leaves & $M^{(\alpha)}=H_m$\\
Munshi and Pan~\cite{MunshiPan2022}
 & Star & All leaves & $M^{(\alpha)}=C_m$\\
Sasmal \emph{et al.}~\cite{Sasmal2023Asymmetric}
 & Asymmetric bilocal & Alice, Charlie & $(H_m\trans,C_m)$ or $(C_{d_m},H_m)$\\
Hsu~\cite{Hsu2024}
 & Asymmetric bilocal & Alice, Charlie & Weighted EBI and tilted CHSH (Sec.~\ref{sm:B4})\\
Michalski \emph{et al.}~\cite{Michalski2026Bilocal}
 & Bilocal & Alice, Charlie & $M^{(1)}=M^{(2)}=h\trans$\\
Tavakoli \emph{et al.}~\cite{Tavakoli2017}
 & Star & All leaves & Real matrices with a common row count\\
Xiao \emph{et al.}~\cite{Xiao2026Unbounded}
 & Bipartite sources & All leaves & $M^{(\alpha)}=L_\alpha\trans$\\
\bottomrule
\end{tabular*}
\end{inlinetable}

\subsection{Equality in the product bound (Corollary~2)}\label{sm:B2}

The product bound retains each party's total contribution but
discards how that total is distributed among rows. To identify
when this loses information, we compare the normalized row
contributions of the bipartite optimizers.

\noindent\textit{Joint optimization.}---%
Set $R_{kj}=D_{j1}$ and absorb $w_{j1}$ into row $j$ at every
independent party. This multiplies the correlator by $w_{j1}^k$,
as required by the $k$th root in Eq.~\textup{\normalfont (3)}.
Fix $\tau\in\{\C,\Q\}$ and write
$F_{\alpha j}(\xi_\alpha)=f_\tau(R_{\alpha j},\xi_\alpha)$, where
$\xi_\alpha$ denotes $\mu^{(\alpha)}$ or $Q^{(\alpha)}$, respectively.
A row $c\id$ contributes the constant $|c|$.
Since both norms in Theorem~1 reduce to the
absolute value in one dimension, applying Eq.~\textup{\normalfont (4)}
to the Case~I expression in Eq.~\textup{\normalfont (5)} gives
\begin{equation}
\beta_\tau=\max_{\xi=(\xi_1,\ldots,\xi_k)}
  \sum_{j=1}^n\left[\prod_{\alpha=1}^k
  F_{\alpha j}(\xi_\alpha)\right]^{1/k}.
\label{eq:sm-joint}
\end{equation}

\noindent\textit{Bipartite bounds.}---%
For fixed $\xi_\alpha$, the largest score in
{$\gm_\alpha^{\mathrm{bip}}$} is $S_\alpha=\sum_j F_{\alpha j}(\xi_\alpha)$.
Classically, the other party can read the assignment and output
the sign of the corresponding row for each input $j$.
In the quantum case, Cauchy--Schwarz bounds each correlator by the
row length $F_{\alpha j}$. The maximally entangled state and the
transposes of the normalized row observables in Sec.~\ref{sm:A3}
attain all these lengths simultaneously~\cite{Cirelson1980}.
An input with zero row length may be measured arbitrarily.
Thus $b_\tau(M^{(\alpha)})=\max_{\xi_\alpha}S_\alpha$.

\noindent\textit{Equality in the product bound.}---%
If some $S_\alpha=0$, the joint score vanishes. Otherwise put
$p_{\alpha j}=F_{\alpha j}/S_\alpha$. The arithmetic--geometric
mean inequality gives the normalized form of H\"older's bound~\cite{Tavakoli2017,Xiao2026Unbounded},
\[
 \frac{\sum_j(\prod_\alpha F_{\alpha j})^{1/k}}
      {(\prod_\alpha S_\alpha)^{1/k}}
 =\sum_j\left(\prod_\alpha p_{\alpha j}\right)^{1/k}
 \leq\frac1k\sum_{\alpha,j}p_{\alpha j}=1 .
\]
Since $S_\alpha\leq b_\tau(M^{(\alpha)})$, this proves
$\beta_\tau\leq U_\tau$. If some bipartite bound vanishes, both
sides are zero. For $U_\tau>0$, equality holds precisely
when some tuple maximizes every $S_\alpha$ and has
$p_{1j}=\cdots=p_{kj}$ for every $j$. Equivalently, the normalized
vectors $\bm f_\alpha^\tau/\|\bm f_\alpha^\tau\|_1$ coincide,
including the positions of all zero entries. For identical matrices
$M$, using a common optimizer gives $\beta_\tau=b_\tau(M)$.

\subsection{Optimal row rescaling (Proposition~1)}\label{sm:B3}

For fixed local variables we can balance the positive contributions
in each row by reciprocal rescalings. The difficulty is to find one
rescaling that remains tight after optimizing the local variables.
We use minimax to exchange these operations and then prove that
the infimum over rescalings is attained.

Discard identically zero terms and index the remaining rows by $[n]$.
If none remain, the claim is immediate.
Write $D_\alpha=\diag(e^{t_{\alpha j}})_j$ with
$\sum_\alpha t_{\alpha j}=0$ for every $j$, so the rescaling preserves
each correlator. Define
$L(\xi,t)=k^{-1}\sum_{\alpha,j}e^{t_{\alpha j}}F_{\alpha j}(\xi_\alpha)$.

For fixed $\xi$, the infimum of $L$ over $t$ is the score in
Eq.~\eqref{eq:sm-joint}. Indeed, each row's arithmetic mean
bounds its geometric mean from above. To approach equality even
with zero entries, add $\varepsilon>0$ to each factor and rescale
the perturbed entries in each row to their geometric mean.
The same scales give no larger a sum for the original entries.
Letting $\varepsilon\downarrow0$ proves the claim.

The domain of $\xi$ is compact and convex, and the constraints on
$t$ are linear. The function $L$ is continuous, convex in $t$,
and concave in $\xi$ because each $F_{\alpha j}$ is affine or
the square root of a nonnegative affine function. By Sion's minimax
theorem~\cite{Sion1958} and independent maximization over the parties,
\begin{equation}
 \beta_\tau=\max_\xi\inf_t L(\xi,t)
 =\inf_t\max_\xi L(\xi,t)
 =\inf_t\frac1k\sum_\alpha b_\tau(D_\alpha M^{(\alpha)}).
 \label{eq:sm-rescaled-mean}
\end{equation}

Uniform signs or identity Gram matrices give a feasible tuple at
which every retained factor is positive, since a nonzero row has
positive mean square under uniform signs. Let $\delta>0$ be the
smallest such factor. Then $H(t)=\max_\xi L(\xi,t)$ satisfies
$H(t)\geq(\delta/k)\exp(\max_{\alpha,j}t_{\alpha j})$.
The zero sums imply $\|t\|_\infty\leq(k-1)\max_{\alpha,j}t_{\alpha j}$,
so the continuous function $H$ tends to infinity with $\|t\|_\infty$
and has a minimizer. At that minimizer Corollary~2
and the arithmetic--geometric mean inequality give
$\beta_\tau\leq[\prod_\alpha b_\tau(D_\alpha M^{(\alpha)})]^{1/k}
\leq H(t)=\beta_\tau$. This proves Proposition~1
and Eq.~\textup{\normalfont (6)} separately for each model.

\noindent\textit{Dependence on the model.}---%
For $k=2$ take $M^{(1)}=\bigl(\begin{smallmatrix}1&1\\1&-1\end{smallmatrix}\bigr)$
and $M^{(2)}=(1,2)\trans$. An overall factor in $D_1$ cancels
against its reciprocal in $D_2$, so put $D_1=\diag(1,r)$,
$D_2=D_1^{-1}$ with $r>0$. The second bipartite bound is $1+2/r$
in either model. At the first party the sum and difference give
the classical bound $2\max\{1,r\}$, whereas the quantum bound is
$\max_{|x|\leq1}(\sqrt{2+2x}+r\sqrt{2-2x})=2\sqrt{1+r^2}$
by Cauchy--Schwarz, with equality at $x=Q_{12}=(1-r^2)/(1+r^2)$.
The classical product is minimized at $r=1$. The derivative of
$\sqrt{1+r^2}(1+2/r)$ has the sign of $r^3-2$, so the quantum
minimum instead occurs at $r=2^{1/3}$.

\subsection{Asymmetric bilocal inequalities (Example~1)}
\label{sm:B4}

\noindent\textit{Coefficient matrices.}---%
Hsu's Eq.~(20) combines a weighted elegant Bell inequality
(EBI) with a tilted CHSH inequality~\cite{Hsu2024,Gisin2009,CHSH1969,Acin2012}.
Write $\beta\in(0,2)$ and $\kappa=\kappa_\beta=\sqrt3/(4\sqrt{8+2\beta^2})$.
In the notation of Ref.~\cite{Hsu2024}, the tilt satisfies
$\sin^2(2\theta)=(4-\beta^2)/(4+\beta^2)$.
Substituting this into the matching conditions (A9)--(A11) there
gives $(\alpha_1,\alpha_2,\alpha_3)=\kappa(2\beta^2,4+\beta^2,4-\beta^2)$.
With $\bm A=(A_0,A_1,A_2,A_3)\trans$, the three rows at each end are
\begin{equation}
 \begin{aligned}
  \bm R_1&=\diag(\alpha_1,\alpha_2,\alpha_3)H\bm A,
  &H&=\begin{pmatrix}1&1&-1&1\\1&1&1&-1\\1&-1&1&1\end{pmatrix},\\
  \bm R_2&=(\beta\id,C_0+C_1,C_0-C_1)\trans,
  &\gm_{\mathrm I}&=\sum_{j=1}^3
  \sqrt{|\langle R_{1j}B_jR_{2j}\rangle|}.
 \end{aligned}
 \label{eq:sm-hsu-rows}
\end{equation}
Here $B_j$ is Bob's observable for group $j$. The first term
is a marginal and carries both the tilt $\beta$ and the weight
$\alpha_1$. The identity costs no measurement input at Charlie.

\smallskip
\noindent\textit{Classical product bound.}---%
Let $u_j=\E|(H\eps)_j|/2$ and $z=\Pr(C_0=C_1)$.
Alice's contribution vector is $(2\alpha_j u_j)_{j=1}^3$ and
Charlie's is $(\beta,2z,2(1-z))$.
For an even number of negative signs in $\eps$, every absolute
row sum of $H$ is two. Otherwise $\eps$ is, up to sign, a row of
$H$ or its orthogonal completion $(-1,1,1,1)$. Thus $\bm u$ ranges
over the convex hull of $\bm 0$, $\one=(1,1,1)\trans$, and
$2\bm e_j$ for the three coordinate vectors $\bm e_j$.
Since $\alpha_2=\alpha_1+\alpha_3$, Alice's maximum sum is
$4\alpha_2$, attained at both $\one$ and $2\bm e_2$.
Charlie's sum is $\beta+2$ for every $z$. Their geometric mean
is $U_\C$ in Example~1.

\smallskip
\noindent\textit{Tight classical bound and row rescaling.}---%
Put $d=\sqrt{\beta/2}$ and use $D_1=\diag(1,d,d)$ and
$D_2=D_1^{-1}$ in Proposition~1.
The rescaled weights on Alice's rows are
$\bm a=(\alpha_1,d\alpha_2,d\alpha_3)$.
They satisfy the triangle inequalities since
$d(\alpha_2-\alpha_3)=d\alpha_1<\alpha_1$ and
$\alpha_1=8\kappa d^4<8\kappa d=d(\alpha_2+\alpha_3)$.
Thus $2\bm a\cdot\bm u$ is maximized at $\one$.
Charlie's rescaled sum is $\beta+2/d$ for every $z$.
Choosing $z=(4+\beta^2)/8$ gives proportional optimal vectors,
$2\bm a=4\kappa\beta\,(\beta,2z/d,2(1-z)/d)$.
By Corollary~2 the rescaled product bound is tight,
\begin{equation}
 \beta_\C^2
 =2(\alpha_1+d\alpha_2+d\alpha_3)(\beta+2/d)
 =4\kappa(\beta^{3/2}+2\sqrt2)^2,\qquad
 U_\C^2-\beta_\C^2=8\kappa\beta(\sqrt2-\sqrt\beta)^2>0 .
 \label{eq:sm-hsu-gap}
\end{equation}
This proves the strict inequality in Example~1
for all $0<\beta<2$.
For the original rows, Alice and Bob always output $+1$.
Charlie sets $C_0=+1$ and takes $C_1=+1$ with probability $z$
and $-1$ otherwise. All three correlators are nonnegative, and
the strategy attains the bound since the reciprocal rescalings
preserve each correlator. At $\beta=1$ we get $z=5/8$,
$\beta_\C\simeq2.83335$, and $U_\C\simeq2.86633$.

\smallskip
\noindent\textit{Quantum upper bound.}---%
We keep the coefficients in Eq.~\eqref{eq:sm-hsu-rows} fixed and
optimize over both source states and all local measurements.
To see how the two ends can attain the bound together, write
\[
 L=\sqrt{4+\beta^2},\qquad
 \bm g=\left(\beta,\frac{L}{\sqrt2},\sqrt{\frac{4-\beta^2}{2}}\right)\trans,
 \qquad \alpha_j=2\kappa g_j^2,\qquad \norm{\bm g}_2=L .
\]
Let $x_j=f_\Q((H\bm A)_j)$ and $y_j=f_\Q(R_{2j})$.
Since $HH\trans=4I_3$, we have $H\trans H\preceq4I_4$ and hence
$\norm{\bm x}_2^2=\Tr(HQ^{(1)}H\trans)\leq4\Tr Q^{(1)}=16$.
At Charlie, $y_1=\beta$ and $y_2^2+y_3^2=4$ by the parallelogram
identity, so $\norm{\bm y}_2=L$. Applying Cauchy--Schwarz twice
to the objective in Eq.~\eqref{eq:sm-joint} gives
\begin{equation}
 \gm_{\mathrm I}\leq\sqrt{2\kappa}\sum_{j=1}^3g_j\sqrt{x_jy_j}
 \leq\sqrt{2\kappa}\,L\sqrt{\bm x\cdot\bm y}
 \leq 2\sqrt{2\kappa}\,L^{3/2}=6^{1/4}L .
 \label{eq:sm-hsu-quantum}
\end{equation}
Both Cauchy--Schwarz inequalities are tight for
$\bm x=4\bm g/L$ and $\bm y=\bm g$.

\smallskip
\noindent\textit{Optimal states and measurements.}---%
The two sources distribute
$|\Phi^+\rangle_{AB_L}\otimes|\Phi^+\rangle_{B_R C}$,
where $|\Phi^+\rangle=(|00\rangle+|11\rangle)/\sqrt2$.
Let $(P_1,P_2,P_3)=(Y,Z,X)$ be Pauli matrices and index the
columns of $H$ by $x=0,1,2,3$. Alice, Charlie, and Bob use
\begin{equation}
 A_x=\frac1L\sum_{j=1}^3 H_{jx}g_jP_j,\qquad
 C_z=\frac{g_2 Z+(-1)^z g_3 X}{2}\quad(z=0,1),\qquad
 (B_1,B_2,B_3)=(-Y\otimes\id,Z\otimes Z,X\otimes X).
 \label{eq:sm-hsu-observables}
\end{equation}
Anticommutation, $\sum_j g_j^2=L^2$, and $g_2^2+g_3^2=4$
give $A_x^2=C_z^2=\id$. Row orthogonality gives
$(H\bm A)_j=4g_jP_j/L$, while
$\bm R_2=(g_1\id,g_2 Z,g_3 X)\trans$.
Bob thus measures the transposes of the two normalized rows,
with $Y\trans=-Y$. In particular, Bob can ignore his second qubit
for $j=1$ because Charlie's row is $\beta\id$.
By the Bell-pair identity in Sec.~\ref{sm:A3},
$\langle R_{1j}B_jR_{2j}\rangle=4\alpha_j g_j^2/L$ for every $j$.
This attains Eq.~\eqref{eq:sm-hsu-quantum}, proving
$\beta_\Q=6^{1/4}L$. Hsu's strategy uses a partially entangled
second pair and attains $\sqrt2 L$~\cite[Eq.~(21)]{Hsu2024}.
For the same Bell expression, optimizing over all strategies
therefore increases the score by a factor $(3/2)^{1/4}$.

\smallskip
\noindent\textit{Strict gap in the original quantum product bound.}---%
At the network optimum just constructed, the original rows give
$F_{1j}=\alpha_j x_j=8\kappa g_j^3/L$ and $F_{2j}=y_j=g_j$
in Eq.~\eqref{eq:sm-joint}. The ratios $F_{1j}/F_{2j}=8\kappa g_j^2/L$
differ for $j=2,3$ since $g_2^2-g_3^2=\beta^2>0$.
Thus Cauchy--Schwarz gives the strict inequality
\[
 \beta_\Q=\sum_{j=1}^3\sqrt{F_{1j}F_{2j}}
 <\sqrt{\Bigl(\sum_j F_{1j}\Bigr)\Bigl(\sum_j F_{2j}\Bigr)}
 \leq\sqrt{b_\Q(M^{(1)})\,b_\Q(M^{(2)})}=U_\Q .
\]

\smallskip
\noindent\textit{Quantum row rescaling.}---%
Split the factor $g_j^2$ equally between the two ends by taking
$D_2=\diag(g_1,g_2,g_3)$ and $D_1=D_2^{-1}$.
All entries on the diagonal are positive for $0<\beta<2$.
Each correlator is unchanged. The two rescaled sums are
$2\kappa\,\bm g\cdot\bm x\leq8\kappa L$ and
$\bm g\cdot\bm y\leq L^2$ by Cauchy--Schwarz.
The measurements in Eq.~\eqref{eq:sm-hsu-observables} realize
$\bm x=4\bm g/L$ and $\bm y=\bm g$, so both sums are maximal.
Thus Proposition~1 gives
\[
 \sqrt{b_\Q(D_1M^{(1)})\,b_\Q(D_2M^{(2)})}
 =\sqrt{(8\kappa L)L^2}=6^{1/4}L=\beta_\Q .
\]

% ===== Section C =====

\section{Case II. Sums and differences}
\label{sm:C}

Each group in Case~II contains two nonzero homogeneous rows at
$\mathscr A_{i_k}$. By Theorem~2(ii)
they reduce to a half-sum and a half-difference after rescaling,
even if one of their weights is zero.
In {Case~II(i)}, the first $k-1$ independent
parties may use arbitrary linear combinations, so Eq.~\textup{\normalfont (4)}
applies directly. We derive the local contributions for
{Case~II(ii)} and then specialize to the
common measurement graph of Case~II(iii).

\subsection{Local measurement correlation matrices}
\label{sm:C1}

Fix one independent party and suppress its index $\alpha$ in
$R_{\alpha,e,s}$. For $e=(u,v)$ and $s=\pm1$, write
$R_{e,s}=(A_u+sA_v)/2$.
Classically, $|R_{e,s}(\eps)|$ is the indicator of
$\epsilon_u\epsilon_v=s$, so $f_\C(R_{e,s},\mu)=(1+sQ_{uv})/2$
with $Q=\E_\mu[\eps\eps\trans]$. The possible $Q$ are exactly
$\setK_m$, since every convex decomposition into sign matrices
gives a single distribution realizing all entries.

More generally, even a weighted pair satisfies
$\E|a\epsilon_u+b\epsilon_v|=[(1+Q_{uv})|a+b|+(1-Q_{uv})|a-b|]/2$.
Pairwise correlations alone need not determine the contribution
of a longer combination. For example,
uniform signs on four inputs conditioned on $\prod_x\epsilon_x=+1$
or $-1$ both give $Q=I_4$, yet $\E|\sum_x\epsilon_x|$ is $1$ or
$2$, respectively.

For projective observables,
$R_{e,s}^2=\id/2+s\{A_u,A_v\}/4$, so
$f_\Q(R_{e,s},Q)^2=(1+sQ_{uv})/2$ for $Q_{uv}=\langle\{A_u,A_v\}\rangle/2$.
Section~\ref{sm:A3} realizes every $Q\in\setE_m$. In
{Case~II(ii)}, substituting these contributions
into Eq.~\textup{\normalfont (4)} leaves one matrix $Q^{(\alpha)}$ per
independent party. Its feasible set is $\setK_{m_\alpha}$ in the classical
model and $\setE_{m_\alpha}$ in the quantum model. The parties may
choose different edges in the same group.

\subsection{Tight bounds for a common measurement graph (Corollary~3)}
\label{sm:C2}

\noindent\textit{From edges to correlation groups.}---%
In {Case~II(iii)}, all independent parties use the same edge $e=(u,v)$
of a common graph on $[m]$ within each group. There is at most one
group per $(e,s)$, so each $W^e$ is a $2\times2$ matrix with zeros
in unused rows. Order its rows and columns as $(+,-)$.
A nonzero row $s$ specifies a group $j=(e,s)$.
Zero rows require no measurement input and are omitted from
the sums in Eqs.~\textup{\normalfont (7)}--\textup{\normalfont (9)}.
The first $k-1$ independent parties use $R_{\alpha,e,s}$,
and the last uses $R_{k,e,r}$ in column $r$. The two columns
share the input assigned to this row at each remaining party.
An active edge contributes one or two such rows, hence
$|E_W|\leq n\leq2|E_W|$. Assigning distinct inputs to
the active rows gives Eq.~\textup{\normalfont (7)}.

\noindent\textit{Two matrix variables.}---%
The first $k-1$ coefficient matrices coincide. Averaging over
permutations as in Sec.~\ref{sm:A5} gives the common matrix
$Q=(k-1)^{-1}\sum_{\alpha<k}Q^{(\alpha)}$ in
Corollary~3 and leaves $P=Q^{(k)}$ unchanged.
In the classical model this follows from linearity of
$Q^{(\alpha)}$ in $\mu^{(\alpha)}$ (Sec.~\ref{sm:C1}).
Conversely, any feasible $Q,P$ can be realized by taking
$Q^{(\alpha)}=Q$ for $\alpha<k$ and $Q^{(k)}=P$.
Thus the reduction preserves the optimum in both directions.
For $a_{e,s}=(1+sQ_{uv})/2$ and $b_{e,r}=(1+rP_{uv})/2$,
the {vectors $\bm z_{(e,s)}^\tau$} have entries
\[
 z^\C_{(e,s),r}=w^e_{sr}a_{e,s}^{(k-1)/k}b_{e,r}^{1/k},
 \qquad
 z^\Q_{(e,s),r}=w^e_{sr}a_{e,s}^{(k-1)/(2k)}b_{e,r}^{1/(2k)}.
\]
The classical objective sums the entries of $\bm z^\C_{(e,s)}$ over
nonzero rows of $W^e$. The quantum objective sums $\|\bm z^\Q_{(e,s)}\|_{q_k}$ over
the same rows. In each norm, $a_{e,s}^{(k-1)/(2k)}$ factors out and
the exponent of $b_{e,r}$ inside the sum is $q_k/(2k)=1/(2k-1)$.
Maximizing over $Q,P\in\setK_m$ in the classical
model and $Q,P\in\setE_m$ in the quantum model gives
Eqs.~\textup{\normalfont (8)} and~\textup{\normalfont (9)},
respectively.

\subsection{Symmetric weights on the complete graph (Corollary~4)}
\label{sm:C3}

Edges sharing an input use entries of the same correlation matrix.
Optimizing each edge separately therefore gives only an upper bound
unless the edge optima can be realized simultaneously. Symmetry
provides a common optimizer here.

For a single edge with $w_{++}=w_{--}=1$ and
$w_{+-}=w_{-+}=\eta\geq0$, let $H_\tau(x,y)$ be its contribution
at $(Q_{uv},P_{uv})=(x,y)$. Negating both entries swaps both signs
and leaves the weights unchanged. Thus
$H_\tau(x,y)=H_\tau(-x,-y)\leq H_\tau(0,0)$ by concavity on
$[-1,1]^2$ (Sec.~\ref{sm:A4}). Independent fair signs and
orthonormal vectors realize $Q=P=I_m$ in the two models, maximizing
every edge at once. Each edge then contributes $1+\eta$ or
$\sqrt2(1+\eta^{q_k})^{1/q_k}$, respectively. Multiplying by
$\binom m2$ gives the two stated bounds. In particular, for $m=2$
and $\eta=0$ only the two diagonal terms survive in
Eq.~\textup{\normalfont (7)}, giving
$|T_{++}^{(k)}|^{1/k}+|T_{--}^{(k)}|^{1/k}$ with classical bound
$1$ and quantum bound $\sqrt2$ for every $k$.

\noindent\textit{Optimal strategies.}---%
In Sec.~\ref{sm:A2}, the partner of each of the first $k-1$
parties uses the sign of its selected row. For the last party's partner use $\epsilon_u$,
the sign of whichever of the two combinations is nonzero.
Independent fair signs then give $T_{e,sr}^{(k)}=2^{-k}$.
For Sec.~\ref{sm:A3} take pairwise anticommuting observables, so
$U_{\alpha,e,s}=\sqrt2\,R_{\alpha,e,s}$ squares to $\id$. The first $k-1$
partners measure $U_{\alpha,e,s}\trans$, and the last measures
$(\sum_r t_{sr}U_{k,e,r})\trans$ with
$t_{sr}=(w^e_{sr})^{q_k/2}/\sqrt{1+\eta^{q_k}}$.
Taking tensor products at common recipients gives
$T_{e,sr}^{(k)}=2^{-k/2}t_{sr}$, as required.

\subsection{Single weight matrix and the bilocal bound (Example~2)}
\label{sm:C4}

For $m=2$ we omit $e$ and write $W=(w_{sr})$. Each of $a,b$
independently ranges over the binary probability simplex in both
models. In fact, fixing the first sign to $+1$ and varying the
mean of the second realizes every off-diagonal entry in $[-1,1]$,
so $\setK_2=\setE_2$.

\noindent\textit{Classical bound for arbitrary $k$.}---%
Set $x_s=a_s^{(k-1)/k}$ and $y_r=b_r^{1/k}$. These substitutions
parametrize the nonnegative unit spheres of conjugate norms.
Equation~\textup{\normalfont (8)} gives
\begin{equation}
\label{eq:sm-single-classical}
 \beta_\C^{(k)}(2,W)
 =\max_{\substack{x,y\geq0\\ \|x\|_{k/(k-1)}=\|y\|_k=1}}x\trans Wy
 =\max_{y\geq0,\,\|y\|_k=1}\|Wy\|_k
 =\|W\|_{k\to k}.
\end{equation}
For $Wy\ne0$, H\"older's inequality is saturated by
$x_s=(Wy)_s^{k-1}/\|Wy\|_k^{k-1}$. Nonnegativity of $W$ implies
$|Wy|\leq W|y|$ entrywise, which justifies restricting $y$ to
nonnegative vectors. In particular, a rank-one matrix $W=uv\trans$
with $u,v\geq0$ has norm $\|u\|_k\|v\|_{k/(k-1)}$. For $k=2$
the norm in Eq.~\eqref{eq:sm-single-classical} is the largest
singular value of $W$. In Example~2,
$W(t)\trans W(t)$ has trace $2+t^2$ and determinant one.
Its larger eigenvalue is $[(t+\sqrt{t^2+4})/2]^2$ for $t\geq0$,
giving the classical bound in Eq.~\textup{\normalfont (10)}.

\noindent\textit{Quantum bound for $k=2$.}---%
Here $q_2=4/3$. Define $D_s(b)=\sum_r w_{sr}^{4/3}b_r^{1/3}$
and $h_r=\sum_s w_{sr}^{4/3}$. Equation~\textup{\normalfont (9)}
gives
\begin{equation}
\label{eq:sm-single-quantum}
 \beta_\Q^{(2)}(2,W)
 =\max_{a,b}\sum_s a_s^{1/4}D_s(b)^{3/4}
 =\max_b\left(\sum_r h_r b_r^{1/3}\right)^{3/4}
 =\left(\sum_r h_r^{3/2}\right)^{1/2}.
\end{equation}
The two maximizations use H\"older's inequality with exponents
$(4,4/3)$ and $(3/2,3)$, respectively. For $W\ne0$, choose
$b_r\propto h_r^{3/2}$ and then $a_s\propto D_s(b)$ to attain
both bounds. For $W=0$ both scores vanish.
For $W(t)$ this gives $\beta_\Q=\sqrt{1+(1+t^{4/3})^{3/2}}$.
We show in Sec.~\ref{sm:E3} that the ratio decreases with $t$,
even though the threshold in Example~2
initially improves.

\subsection{Critical visibilities at fixed measurements (Example~2)}
\label{sm:C5}

\noindent\textit{Correlations for the fixed measurements.}---%
In Example~2, each source distributes
$\rho(v)=v|\Phi^+\rangle\langle\Phi^+|+(1-v)\id_4/4$ with
$|\Phi^+\rangle=(|00\rangle+|11\rangle)/\sqrt2$.
Write $O(\theta)=Z\cos\theta+X\sin\theta$ for Pauli matrices $Z,X$.
With $\alpha=\pi/8$ and $\phi=\pi/3$, Alice and Charlie measure
$A_x=O((-1)^x\alpha)$ and $C_z=O((-1)^z\phi)$, respectively,
for $x,z\in\{0,1\}$. Bob uses $B_0=Z\otimes O(\phi)$ in row $+$
and $B_1=X\otimes X$ in row $-$. The first tensor factor acts on
his qubit from Alice's source.

The combinations $R_s^A=(A_0+sA_1)/2$ are $Z\cos\alpha$ and
$X\sin\alpha$. Similarly, $R_r^C=(C_0+rC_1)/2$ gives $Z\cos\phi$
and $X\sin\phi$. On each link $\langle ZZ\rangle=\langle XX\rangle=v$
and $\langle XZ\rangle=\langle ZX\rangle=0$. Multiplying the two
link correlations gives
\[
 T^{(2)}=\begin{pmatrix}I&K\\0&J\end{pmatrix}
 =v^2\begin{pmatrix}
 \cos\alpha\cos^2\phi & \cos\alpha\sin^2\phi\\
 0 & \sin\alpha\sin\phi
 \end{pmatrix}.
\]
The BRGP inequality~\cite{Branciard2012} uses the diagonal entries
$\sqrt{|I|}+\sqrt{|J|}\leq1$. The same data give
$K=\langle R_+^A B_0 R_-^C\rangle$. Write the diagonal score as
$vF$ and $\sqrt{|K|}=vG$, where
$F=\sqrt{\cos\alpha}\cos\phi+\sqrt{\sin\alpha\sin\phi}$
and $G=\sqrt{\cos\alpha}\sin\phi$.

\noindent\textit{Optimization over BRGP relabelings.}---%
Exchanging the inputs at an end reverses the sign of the difference.
Flipping one output interchanges the sum and difference up to signs.
Thus all relabelings act by signed permutations on the two combinations
at each end and on Bob's two observables. Since
$\langle R_-^A B_0 R_r^C\rangle=\langle R_+^A B_1 R_r^C\rangle=0$
for both $r$, a mismatch between Alice and Bob makes both terms
vanish. When they match, the two Charlie assignments give $(I,J)$
or $(K,0)$ up to signs and order. The largest BRGP score is therefore
$v\max\{F,G\}=vF$, with threshold $v_{\rm c}^{\rm BRGP}=1/F$.

\noindent\textit{Optimal weight for the cross term.}---%
For $W(t)=\bigl(\begin{smallmatrix}1&t\\0&1\end{smallmatrix}\bigr)$
and $0\leq t\leq1$, Eq.~\eqref{eq:sm-single-classical} gives
$\beta_\C(t)=(t+\sqrt{t^2+4})/2$. Set $x=1/\beta_\C(t)$, so
$t=x^{-1}-x$. Completing the square gives
\[
 \frac{1}{v_{\rm c}(t)}
 =x(F+tG)=G+\frac{F^2}{4G}-G\left(x-\frac{F}{2G}\right)^2 .
\]
Since $F/G\simeq1.26894$, the maximizer $x_*=F/(2G)$ lies in
$[(\sqrt5-1)/2,1]$. Thus $t_*=x_*^{-1}-x_*\simeq0.941653$ and
$v_{\rm c}^{\rm MGWM}=4G/(F^2+4G^2)\simeq0.856531$.
This gives the two thresholds in Example~2.
For $v_{\rm c}^{\rm MGWM}<v\leq v_{\rm c}^{\rm BRGP}\simeq0.946720$,
Eq.~\textup{\normalfont (10)} at $t=t_*$ detects nonlocality
while every relabeling of BRGP is satisfied.

% ===== Section D =====
\section{Suprema of quantum-to-classical bound ratios (Theorem~3)}\label{sm:D}

Fix $k\geq2$ and consider expressions with $\beta_\C>0$.
To bound the ratio of two maxima, we start from a quantum optimizer
and construct a feasible classical point. Its score gives a lower
bound on $\beta_\C$ and hence an upper bound on $R$ whenever the
score is positive. The key is to control all rows at each party with
one distribution, since optimizing each row separately can give
incompatible assignments.
We then show that each bound in Eq.~\textup{\normalfont (11)} can be
approached or attained by admissible expressions.

\subsection{Classical and quantum contributions of local linear combinations}\label{sm:D1}

For one party fix real unit vectors $\bm v_x$ with Gram matrix $Q$.
For each local row $L_j=\sum_x c_{jx}A_x$ write
$y_j=f_\Q(L_j,Q)=\|\sum_x c_{jx}\bm v_x\|_2$ and
$a_j(\eps)=|\sum_x c_{jx}\epsilon_x|$. We seek a single distribution
$\mu$ such that
\begin{equation}
 y_j\leq\kappa\,\E_\mu a_j(\eps)=\kappa\,f_\C(L_j,\mu)
 \qquad\text{for every }j.
 \label{eq:sm-local-comparison}
\end{equation}
Rows proportional to the identity satisfy this for every $\mu$
when $\kappa\geq1$, so we omit them in the local argument.

\noindent\textit{Arbitrary coefficients.}---%
Put $K=\KG$. For a probability vector $\bm\omega$ on the rows,
apply the real Grothendieck inequality~\cite{Grothendieck1953,Pisier2012}
to $M_{jx}=\omega_j c_{jx}$. The bipartite bounds in Sec.~\ref{sm:B2} give
\begin{equation}
 \bm\omega\cdot\bm y\leq b_\Q(M)\leq K b_\C(M)
 =K\max_{\eps}\bm\omega\cdot\bm a(\eps).
 \label{eq:sm-weighted-grothendieck}
\end{equation}
Thus for each $\bm\omega$ some $\mu$ makes the weighted deficit
$L(\mu,\bm\omega)=\bm\omega\cdot(\bm y-K\E_\mu\bm a)$ nonpositive.
The deficit is affine in each probability vector.
Minimax~\cite{Sion1958} gives
$\min_\mu\max_{\bm\omega}L=\max_{\bm\omega}\min_\mu L\leq0$.
The inner maximum on the left picks the largest row deficit,
so a minimizing $\mu$ satisfies Eq.~\eqref{eq:sm-local-comparison}
with $\kappa=K$ for every row.

\smallskip
\noindent\textit{Sums and differences.}---%
We mix random hyperplane rounding~\cite{Goemans1995} with independent
signs. With probability $\pi/4$ draw one standard Gaussian vector $\bm g$
in the span of the $\bm v_x$ and set
$\epsilon_x=\sgn(\bm g\cdot\bm v_x)$ for all $x$. Otherwise draw
independent fair signs. For vectors separated by angle $\theta$,
the two sectors of opposite signs have total angle $2\theta$,
so the Gaussian rule gives opposite signs with probability $\theta/\pi$.
This holds at $\theta=0,\pi$ as well. Thus for the mixture,
\[
 p_-(\theta)=\tfrac12+\tfrac14(\theta-\pi/2)
 \geq \sin(\theta/2)/\sqrt2 .
\]
The left side is the tangent to the concave right side at
$\theta=\pi/2$. The agreement probability is
$p_+(\theta)=p_-(\pi-\theta)\geq\cos(\theta/2)/\sqrt2$.
By Sec.~\ref{sm:C1}, $p_-(\theta)$ and $p_+(\theta)$ are the classical
contributions of the half-difference and half-sum, respectively.
Their quantum counterparts are $\sin(\theta/2)$ and $\cos(\theta/2)$.
This proves Eq.~\eqref{eq:sm-local-comparison} with $\kappa=\sqrt2$
simultaneously for all pairs, even those sharing an input.

\smallskip
\noindent\textit{Network bound.}---%
At a quantum optimizer in Eq.~\textup{\normalfont (4)}, apply
Eq.~\eqref{eq:sm-local-comparison} with constant $\kappa_\alpha$
at party $i_\alpha$. Choose the resulting distributions independently.
The {definition of $\bm z_j^\tau$} then gives
$z_{jr}^\Q\leq(\prod_\alpha\kappa_\alpha)^{1/k}z_{jr}^\C$.
Since $q_k>1$, we obtain
\begin{equation}
 \beta_\Q=\sum_j\norm{\bm z_j^\Q}_{q_k}
 \leq\sum_j\norm{\bm z_j^\Q}_1
 \leq\left(\prod_{\alpha=1}^k\kappa_\alpha\right)^{1/k}\beta_\C .
 \label{eq:sm-ratio-product}
\end{equation}

\subsection{Case I. Arbitrary linear combinations}\label{sm:D2}

In Case~I we can take $\kappa_\alpha=K$ at every independent party, so
Eq.~\eqref{eq:sm-ratio-product} gives $R\leq K$.
Conversely, choose a sequence of nonzero finite matrices $M$ with
$b_\Q(M)/b_\C(M)\to K$. For each matrix, let all $k$ independent
parties use $M$ and assign a distinct input to each row at every
remaining party. By Corollary~2,
$\beta_\tau=b_\tau(M)$ in both models. The network ratios therefore
approach $K$, proving $\sup R=\KG$.

\subsection{Case II(i). Sums and differences at the last independent party}\label{sm:D3}

In {Case~II(i)}, take $\kappa_\alpha=K$
for $\alpha<k$ and $\kappa_k=\sqrt2$. Then
Eq.~\eqref{eq:sm-ratio-product} gives $R\leq K^{(k-1)/k}2^{1/(2k)}$.
To approach this bound, let $B_\tau=b_\tau(M)$ for a nonzero finite
matrix $M$. Choose vectors attaining $B_\Q$ and let
$y_l=\|\sum_x M_{lx}\bm v_x\|_2$, so $\sum_l y_l=B_\Q$.

For each $y_l>0$, form two groups $(l,s)$, $s=\pm1$, using the
same row $l$ of $M$ at the first $k-1$ parties in both groups.
All groups use the same edge $(1,2)$ at $i_k$. Each group has
its own row of $W^{(1,2)}$ and a distinct input at each remaining
party. The label $s$ selects a column of this row. At the chosen
quantum vectors the first $k-1$ parties contribute a factor
$y_l^{(k-1)/k}$. A weight proportional to $y_l^{1/k}$ restores
the linear dependence on $y_l$ needed to sum to $B_\Q$.
For $\eta\geq0$, set
\begin{equation}
 D_{(l,s),r}=(A_{i_k,1}+rA_{i_k,2})/2,\qquad
 w_{(l,s),s}=y_l^{1/k},\qquad w_{(l,s),-s}=\eta\,y_l^{1/k}.
 \label{eq:sm-ratio-weights}
\end{equation}
Write $a_{\alpha l}$ for the classical contribution of row $l$ at
party $i_\alpha$, and $u_\pm$ for the last party's contributions.
Since $u_++u_-=1$, concavity gives
$u_+^{1/k}+u_-^{1/k}\leq2^{1-1/k}$. Summing the two groups and
applying H\"older's inequality with $\sum_l a_{\alpha l}\leq B_\C$
gives
\[
 \beta_\C\leq(1+\eta)2^{1-1/k}
 \max_{\{\mu^{(\alpha)}\}}\sum_l
 \left(y_l\prod_{\alpha<k}a_{\alpha l}\right)^{1/k}
 \leq(1+\eta)2^{1-1/k}B_\Q^{1/k}B_\C^{(k-1)/k}.
\]
Use the chosen quantum vectors at the first $k-1$ parties and
orthogonal vectors at the last. Both last-party factors equal
$2^{-1/2}$, so each group contributes
$2^{-1/(2k)}y_l(1+\eta^{q_k})^{1/q_k}$ by Theorem~1.
Summing both groups for every $l$ and dividing by the classical
upper bound yields
\[
 R\geq 2^{1/(2k)}
 \left(\frac{B_\Q}{B_\C}\right)^{(k-1)/k}
 \frac{(1+\eta^{q_k})^{1/q_k}}{1+\eta}.
\]
At $\eta=0$ each group still contains both local combinations,
with one weight zero as allowed in Theorem~3.
At least one $y_l$ is positive, so independent fair signs give
$\beta_\C>0$. Letting $B_\Q/B_\C\to K$ proves sharpness.
The same supremum holds
with strictly positive weights by letting $\eta\downarrow0$.

\subsection{Cases II(ii) and II(iii). Sums and differences at all independent parties}\label{sm:D4}

In {Case~II(ii)}, Sec.~\ref{sm:D1} gives
$\kappa_\alpha=\sqrt2$ for every independent party. Thus
Eq.~\eqref{eq:sm-ratio-product} gives $R\leq\sqrt2$ for arbitrary
measurement graphs and nonnegative weights. This bound also holds
in Case~II(iii), which imposes a common edge in each group and a
common sign at the first $k-1$ parties.
The {two-input inequality} with
$m=2$ and $W=I_2$ belongs to both cases. Corollary~4
at $\eta=0$ gives $\beta_\C=1$ and $\beta_\Q=\sqrt2$. Thus both
cases attain $\max R=\sqrt2$ for every $k\geq2$.

Finally, $K\geq10/7>\sqrt2$~\cite{Fishburn1994,Pisier2012}.
The supremum in Case~II(i) is $K(\sqrt2/K)^{1/k}$,
which lies strictly between $\sqrt2$ and
$K$ and increases to $K$ as $k$ grows. This proves the ordering
of the three suprema in Eq.~\textup{\normalfont (11)}.
The three suprema allow the input counts to vary. We next compare
particular inequalities at fixed input counts.

% ===== Section E =====
\section{Comparisons with existing network Bell inequalities}
\label{sm:E}

There are two ways to compare the inequalities at fixed input
counts. We first allow each test its own optimal strategy and
compare the ratios $\beta_\Q/\beta_\C$. For the comparisons in
Table~II, we then hold the source
states and measurements fixed and ask which tests detect
nonlocality in the resulting data. The two questions can have
different answers because a prescribed realization can score
below the tight quantum bound.

\subsection{Comparison with the EBI-based bilocal inequality}
\label{sm:E1}

\noindent\textit{Reference bound.}---%
Alice, Bob, and Charlie have three, four, and three inputs,
respectively. The bilocal inequality derived from the elegant
Bell inequality (EBI)
of Gisin~\cite{Gisin2009} uses the standard matrix in Eq.~(15)
in Ref.~\cite{Michalski2026Bilocal}, with ratio
$R_{\mathrm{EBI}}=2/\sqrt{3}$. Figure~3(a)
uses this specific benchmark. The rotated matrices in Eq.~(16)
of that reference give different ratios.

To see this, take the same matrix $H_3$ from
Table~\ref{tab:recovery} at both ends, up to an overall
normalization. For any sign string the four absolute row sums are
$3,1,1,1$ in some order. The squared row lengths for any quantum
Gram matrix sum to $12$ since $H_3\trans H_3=4I_3$. By
Cauchy--Schwarz the four lengths sum to at most $4\sqrt3$,
attained with orthogonal inputs.
Corollary~2 therefore gives the ratio
$4\sqrt3/6$.

\smallskip
\noindent\textit{Two edges sharing an input.}---%
In Eq.~\textup{\normalfont (12)}, the pairs $(1,2)$ and $(1,3)$ carry the same block
$W(\alpha)=\bigl(\begin{smallmatrix}1&\sin^2\alpha/4\\0&\cos\alpha\end{smallmatrix}\bigr)$
for $|\alpha|<\pi/2$. We set $W^{(2,3)}=0$ and assign a distinct
Bob input to each of the four active rows. Each edge is bounded
by the single-edge optimum. To attain both optima, simply repeat
input~2 for input~3 at each end and repeat Bob's two measurements
on the corresponding rows. Indeed, for any optimal off-diagonal
entry $\rho$, duplicating the second sign or unit vector gives
\begin{equation}
\label{eq:sm-completion}
 G(\rho)=\begin{pmatrix}1&\rho&\rho\\ \rho&1&1\\ \rho&1&1\end{pmatrix}
 \in\setK_3\subseteq\setE_3 .
\end{equation}
One may also take $G_{23}=G_{32}=\rho^2$ by fixing the first sign to
$+1$ and drawing the other two independently with mean $\rho$.
Either choice doubles both bounds. With $x=\sin^2\alpha$,
Eqs.~\eqref{eq:sm-single-classical} and~\eqref{eq:sm-single-quantum} give
\[
R(\alpha)=
\frac{\sqrt{1+\big[(x/4)^{4/3}+(1-x)^{2/3}\big]^{3/2}}}
{\|W(\alpha)\|_{2\to2}} .
\]
The expression in square brackets has derivative
$[(x/4)^{1/3}-2(1-x)^{-1/3}]/3<0$.
Also, $W^{\mathsf T}W=\id_2+xH(x)$ with
$H(x)=\bigl(\begin{smallmatrix}0&1/4\\1/4&-1+x/16\end{smallmatrix}\bigr)$.
The negative determinant of $H(x)$ makes $\lambda_{\max}(H(x))$ positive,
and the Rayleigh principle makes this eigenvalue nondecreasing
in $x$. Thus $R$ is even and decreases strictly with $|\alpha|$
from $\sqrt{2}$ at zero, attained with $Q=P=\id_3$, to the limit
$1$ as $|\alpha|\to\pi/2$. The unique positive crossing with
$R_{\mathrm{EBI}}$ is $\alpha_{\mathrm c}\simeq1.00545$.
Our ratio is larger precisely for $|\alpha|<\alpha_{\mathrm c}$.

\subsection{Comparison with the chained network inequality}
\label{sm:E2}

\noindent\textit{Bounds for the chained inequality.}---%
Consider a connected network of $N\geq3$ parties with
independent bipartite sources and $m\geq2$ inputs per party
[Fig.~3(b)]. Assume the leaf set
$\mathcal L=\{i\in[N]:|\mathbf S_i|=1\}$ has at least two members.
No two leaves share a source, since they would form an isolated
two-party component. For any independent set $\mathcal I$ of size
$k\geq2$, put $\bs_j=\prod_{\ell\in\Ic}B_{\ell,j}$ and
$A_{i,m+1}=-A_{i,1}$ for $i\in\mathcal I$. Taking $\mathcal I=\mathcal L$
recovers the network extension of the chained Bell
inequality~\cite{Braunstein1990,Xiao2026Unbounded},
\begin{equation}
\label{eq:sm-chain}
\mathcal S_{\mathrm{ch}}=\sum_{j=1}^m |J_j|^{1/k}\leq m-1,
\qquad J_j=\left\langle \bs_j\prod_{i\in\mathcal I}
\frac{A_{i,j}+A_{i,j+1}}{2}\right\rangle .
\end{equation}
This is an MGWM expression with
$W^{(u,v)}=\diag(\mathbf 1_{\{v=u+1\}},\mathbf 1_{\{u=1,\,v=m\}})$.
Assign input $j$ to the plus row of $(j,j+1)$ for $j<m$ and
input $m$ to the minus row of $(1,m)$. The last correlator is
$J_m=(-1)^k T^{(k)}_{(1,m),--}$, so its magnitude is unchanged.
There are $m$ active rows, including at $m=2$ when the two rows
belong to one edge.

Each row has a single active term, so this is also a Case~I
expression with matrix $C_m/2$ at every independent party, up to
a row sign. By Corollary~2 it suffices to
optimize the bipartite expression. A sign string must change sign
at least once on the path from $\epsilon_1$ to $-\epsilon_1$.
Constant signs attain $m-1$.

For the chained quantum bound~\cite{Wehner2006}, let $\theta_j$
denote the angle between
successive unit vectors, with $\bm v_{m+1}=-\bm v_1$.
The spherical triangle inequality gives $\sum_j\theta_j\geq\pi$.
Concavity and monotonicity of cosine on $[0,\pi/2]$ give
$\sum_j\cos(\theta_j/2)\leq m\cos[\pi/(2m)]$, attained by equal
steps along a semicircle. Thus
$R_{\mathrm{ch}}(m)=c_m:=m\cos[\pi/(2m)]/(m-1)$ for any such
independent set. Writing $z=(\pi/2)(1-1/m)$ gives
$c_m=(\pi/2)\sin z/z$, strictly decreasing in $m$ since
$\sin z/z$ decreases on $(0,\pi/2)$.

\smallskip
\noindent\textit{A measurement graph with $m$ active rows.}---%
For even $m=2h$ use the pairs $(2j-1,2j)$, $1\leq j\leq h$,
with both rows active. For odd $m=2h+3$ use the same $h$ pairs
and a triangle on the remaining three inputs, with one active row
per edge. Both choices cover every input with exactly $m$ rows.

Each pair carries diagonal weights $1$ and off-diagonal
weights $1/4$. Corollary~4 with $m=2$
and $\eta=1/4$ gives the tight bounds $5/4$ and
$b_k=\sqrt2(1+4^{-q_k})^{1/q_k}$ for each pair.
On the triangle $(a,b,c)=(m-2,m-1,m)$, use $\diag(1,0)$ on
$(a,b),(b,c)$ and $\diag(0,1)$ on $(a,c)$.
These terms give Eq.~\eqref{eq:sm-chain} at $m=3$ up to a
factor $(-1)^k$ in the last correlator, immaterial under the
absolute value. The triangle bounds are $2$ and $3\sqrt3/2$.

The components use disjoint inputs. Concatenating independent sign
strings or taking direct sums of the Gram matrices for $Q$ and $P$
realizes all component optima together by Theorem~1.
Thus $(\beta_{\mathrm C},\beta_{\mathrm Q})=h(5/4,b_k)$ for
even $m$, with $(2,3\sqrt3/2)$ added for odd $m=2h+3$.

\smallskip
\noindent\textit{Ratio comparison and large-$m$ limit.}---%
For even $m$ the common factor $h$ cancels. For odd $m$ the
triangle contributes fixed amounts to both bounds while the
pair contributions grow with $h$. Dividing gives
Eq.~\textup{\normalfont (13)}. The even ratio is
$R(2,k)=4b_k/5$, and for odd $m$ the correction is
$R(m,k)-R(2,k)=16[3\sqrt3/4-R(2,k)]/(5m+1)$.

As $k$ increases, $q_k$ decreases strictly, so the $\ell_{q_k}$
norm of $(1,1/4)$ increases strictly. Since
$R(2,2)\simeq1.262534<3\sqrt3/4<R(2,3)\simeq1.307368$,
the odd subsequence approaches $R(2,k)$ monotonically from
above for $k=2$ and from below for $k\geq3$, with error
$O(1/m)$. The reference ratio $c_m$ tends to one.
For $m=2$ the pair weights give $R(2,k)<\sqrt2$ since $q_k>1$,
whereas $W=\id_2$ recovers $\sqrt2$. For $m=3$ the ratios agree.
For every $m\geq4$, $R(m,k)\geq R(2,2)>c_4\geq c_m$.
Theorem~1 applies to any independent set of the same size.
For $m\geq4$ there is at least one pair, so replacing the leaves
by a larger independent set, whenever available, strictly
increases the gap over the same chained benchmark.

\subsection{Asymmetric bilocal comparisons}
\label{sm:E3}

\noindent\textit{A common strategy for repeated blocks.}---%
As in {Case~II(ii)}, Alice and Charlie may
have different input counts and select different edges in a group.
Here we also allow several groups to share an input at Bob, so
Theorem~1 does not directly guarantee simultaneous
attainment. We bound each block separately and exhibit a common
optimal strategy.

Alice, Bob, and Charlie use input labels
$\{0,\ldots,d_m-1\}$, $[q]$, and $\{0,\ldots,m-1\}$, respectively, where
$d_m=2^{m-1}$ and $m\geq3$. The two asymmetric bilocal families considered in
Ref.~\cite{Sasmal2023Asymmetric} have $q=m$ and $q=d_m$,
respectively. We call these families I and II within this
subsection. To repeat a single block while covering every
input, we use a star centered at $0$ at each end and cycle
through Charlie's shorter list of edges.
For $i=1,\ldots,n_b=d_m-1$, pair
Alice's edge $(0,i)$ with Charlie's edge $(0,j_i)$, where
$j_i=1+[(i-1)\bmod(m-1)]$. With $p=\lceil q/2\rceil$,
assign Bob the inputs $y(i,+)=1+[(i-1)\bmod p]$ and
$y(i,-)=p+1+[(i-1)\bmod(q-p)]$. The two sign groups are
disjoint, and $n_b\geq\max\{m-1,p,q-p\}$ ensures that every
input is used.

Let $T_{i,sr}=\langle(A_0+sA_i)B_{y(i,s)}(C_0+rC_{j_i})\rangle/4$.
For $W(t)=\bigl(\begin{smallmatrix}1&t\\0&1\end{smallmatrix}\bigr)$,
$0\leq t\leq1$, the score is the sum over $i$ of
$\sqrt{|T_{i,++}|}+t\sqrt{|T_{i,+-}|}+\sqrt{|T_{i,--}|}$.
Within each block Bob's two inputs are distinct, so
Eqs.~\eqref{eq:sm-single-classical} and~\eqref{eq:sm-single-quantum}
bound its classical and quantum scores, respectively.

To attain the sum of the bounds, take one optimal single-block
strategy in the relevant model. Alice and Charlie each use
their first setting for input $0$ and their second setting for
all positive inputs. Bob uses one setting for all labels in
the $+$ group and the other for all labels in the $-$ group.
Thus every input label occurs, yet the optimal block is
reproduced $n_b$ times with only two settings per party.
The ratio is independent of the number of repetitions because
both bounds acquire the same factor $n_b$.

As in Sec.~\ref{sm:C4}, the single-block classical bound is
$(t+\sqrt{t^2+4})/2$,
and $(h_+,h_-)=(1,1+t^{4/3})$. Both families therefore give
\[
R(t)=\frac{2\sqrt{1+(1+t^{4/3})^{3/2}}}{t+\sqrt{t^2+4}} .
\]

\begin{figure}[!htb]
\centering
\includegraphics[width=.53\linewidth]{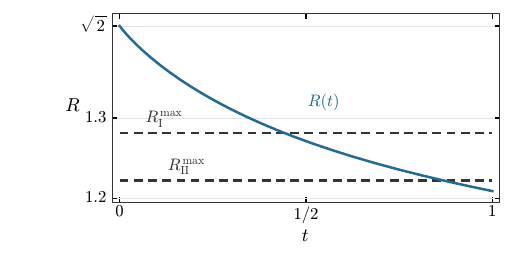}
\caption{Ratio for the repeated block $W(t)$ on $0\leq t\leq1$.
The dashed lines give the maxima over $m\geq3$ for the two
asymmetric bilocal benchmarks. The curve crosses them at
$t_{\mathrm I}\simeq0.440684$ and $t_{\mathrm{II}}\simeq0.867688$.}
\label{fig:sm-asymmetric}
\end{figure}

\noindent\textit{Reference ratios.}---%
We specify the row convention for the two comparisons with
Ref.~\cite{Sasmal2023Asymmetric}. In the notation of
Table~\ref{tab:recovery} we pair $(H_m\trans,C_m)$ for
family I and $(C_{d_m},H_m)$ for family II. In both families
we close the $q$-input chain after exactly $q$ settings.
With input labels starting at zero, the last row is Charlie's
$C_{m-1}-C_0$ in family I and Alice's $A_{d_m-1}-A_0$ in family II. At $m=3$ these
choices give the $(4,3,3)$ and $(4,4,3)$ scenarios, respectively.

For $H_m$, the sum of the absolute row values is independent of the sign string.
Counting sign strings by their number of negative entries gives
\[
 b_\C(H_m)=\frac12\sum_{h=0}^m\binom mh|m-2h|
 =m\binom{m-1}{\lfloor(m-1)/2\rfloor}.
\]
The last equality follows by pairing $h$ with $m-h$ and using
$(m-2h)\binom mh=m[\binom{m-1}h-\binom{m-1}{h-1}]$.
Since $H_m\trans H_m=d_m I_m$, the sum of squared quantum
row lengths is $m d_m$. Orthogonal input vectors give equal
lengths, hence $b_\Q(H_m)=d_m\sqrt m$. Transposition exchanges
the two parties and preserves both bipartite bounds.

For both orientations, optimal row contributions can be made
uniform. For $H_m$ take uniform sign strings or orthogonal unit
vectors. For $H_m\trans$ in the quantum case take the normalized
rows of $H_m$ as input vectors. Classically, permuting the $m$
coordinates permutes the representatives of opposite sign strings
up to signs. The induced signed permutation of the $d_m$ inputs
therefore permutes the absolute row contributions of $H_m\trans$.
Averaging a maximizing assignment over these permutations makes
all $m$ contributions equal. The chained matrix $C_q$ likewise
has uniform optimal contributions, by randomizing the position
of its sole failed sign constraint or using equal angular steps
as in Sec.~\ref{sm:E2}. Thus Corollary~2
applies with equality in each model. With
\[
 g_m=\frac{d_m}{\sqrt m\binom{m-1}{\lfloor(m-1)/2\rfloor}},\qquad
 c_q=\frac{q\cos[\pi/(2q)]}{q-1},
\]
the reference ratios are $R_{\mathrm I}(m)=\sqrt{g_m c_m}$
and $R_{\mathrm{II}}(m)=\sqrt{g_m c_{d_m}}$.

\smallskip
\noindent\textit{Largest reference ratios and crossings.}---%
Canceling factorials gives $g_{m+2}/g_m=\sqrt{m(m+2)}/(m+1)<1$
for even $m$ and $g_m/g_{m+1}=\sqrt{m/(m+1)}<1$ for odd $m$.
Thus $g_{2j+1}<g_{2j+2}\leq g_4$ for $j\geq1$, covering all $m\geq3$.
Moreover, $c_q$ decreases strictly with $q$ by Sec.~\ref{sm:E2}.
Both ratios are therefore maximal among $m\geq4$ at $m=4$.
The values at $m=3$, approximately $1.224745$ and $1.192646$,
are smaller. The two global maxima are
$R_{\mathrm I}^{\max}=(4/3)\sqrt{\cos(\pi/8)}\simeq1.281582$
and $R_{\mathrm{II}}^{\max}=\sqrt{(32/21)\cos(\pi/16)}\simeq1.222510$.

To locate the crossings, put $u=\sqrt{1+t^{4/3}}$.
Logarithmic differentiation gives
$R'(t)/R(t)=t^{1/3}/(u^2+u^{-1})-1/\sqrt{t^2+4}<0$.
Indeed, $u\geq1$ implies
$t^{2/3}(t^2+4)=u^4+1-2(1-t^{2/3})^2
<u^4+2u+u^{-2}=(u^2+u^{-1})^2$.
As $R(0)=\sqrt2$ and $R(1)\simeq1.209268$, the equations
$R(t_j)=R_j^{\max}$ have unique solutions
$t_{\mathrm I}\simeq0.440684$ and $t_{\mathrm{II}}\simeq0.867688$.
For each family $j$, the improvement holds for every $m\geq3$
exactly when $0\leq t<t_j$. In particular,
$R(1/4)\simeq1.3228$ exceeds both maxima
(Fig.~\ref{fig:sm-asymmetric}).

\subsection{Fixed measurements and the hybrid star}
\label{sm:E4}

The BRGP comparison in the first row of
Table~II is derived in
Sec.~\ref{sm:C5}. For the remaining two rows we use the same
network, selected parties, inputs, source states, and measurements
for both tests within each comparison.

\smallskip
\noindent\textit{Visibility for independent white noise.}---%
Let $M$ be the number of independent sources and
$k$ the number of selected independent parties. Source $\mathscr S_\ell$
prepares $\rho_\ell(v)=v|\chi_\ell\rangle\langle\chi_\ell|+
(1-v)\id_{d_\ell}/d_\ell$, where $d_\ell$ is its total Hilbert
space dimension and $v\in[0,1]$ is common to all sources.
For the product measurements used below, regrouping the
observable factors by source gives a tensor product of traceless
operators, one per source. Each source's white-noise term therefore
drops out and the full correlator acquires a factor $v^M$.
Taking the $k$th roots gives
\begin{equation}
\label{eq:sm-visibility}
\mathcal S(v)=v^{M/k}\mathcal S(1),\qquad
v_{\mathrm c}:=
\begin{cases}
\left[\beta_{\mathrm C}/\mathcal S(1)\right]^{k/M},&\mathcal S(1)>0,\\[3pt]
+\infty,&\mathcal S(1)=0.
\end{cases}
\end{equation}
Here $\mathcal S(1)$ is the value for the specified pure states
and measurements. Strict violation occurs exactly when $v>v_{\mathrm c}$.
Thus a physical visibility $v\in[0,1]$ can yield a violation
if and only if $v_{\mathrm c}<1$.
We use $O(\phi)=\cos\phi\, Z+\sin\phi\, X$ with Pauli matrices
$X,Z$, $|\Phi^+\rangle=(|00\rangle+|11\rangle)/\sqrt2$, and
$|\mathrm{GHZ}_n\rangle=(|0\rangle^{\otimes n}+|1\rangle^{\otimes n})/\sqrt2$.
For the hybrid star we label the inputs $0,1$.

\smallskip
\noindent\textit{Comparison with Luo's inequality.}---%
We vary the entanglement angle $\theta$ on three links to
determine when the improvement in the second row of Table~II
persists. At each $\theta$ we fix the measurements and the row
assignment and find the minimum critical visibility over all
nonzero, entrywise nonnegative $2\times2$ weight matrices.
The resulting threshold improves on Luo's except at one angle.

We use the hybrid star in Fig.~3(b) of
Ref.~\cite{Luo2018Efficient} at $n=2$. Four sources connect
$A_i$ to $D_i$ for $i=1,\ldots,4$, and a fifth connects
$D_1,\ldots,D_4$. Here $(D_1,D_2,D_3,D_4)=(B_1,C_1,C_2,B_2)$
in that figure. Both tests select the four leaves $A_i$, so
$N=8$, $M=5$, and $k=4$. Write
$|\psi_\xi\rangle=\cos\xi|00\rangle+\sin\xi|11\rangle$.
The pure components are $|\psi_\theta\rangle$ on the first
three links, $|\psi_\eta\rangle$ on the fourth, and
$|\mathrm{GHZ}_4\rangle$ on the fifth, where
$0<\theta\leq\pi/4$ and $\eta=\tfrac12\arcsin(1/4)$.
Put $\tau=\sin(2\theta)$, $\alpha=\arctan\tau$, and $p=3/4$.
For the second row of Table~II we take $\theta=\pi/4$,
so $\tau=1$ and $\alpha=\pi/4$.

For $i\leq3$ use $A_{i,x}=O((-1)^x\alpha)$, and set
$A_{4,0}=Z$, $A_{4,1}=O(\pi/3)$. At each $D_i$ the first tensor factor acts on the
bipartite qubit and the second on the GHZ qubit. Use $D_{i,0}=Z\otimes Z$ for all $i$,
$D_{i,1}=X\otimes X$ for $i\leq3$, and $D_{4,1}=Z\otimes X$.
For $e=(0,1)$ take $\mathcal B_{e,+}=\prod_iD_{i,0}$ and
$\mathcal B_{e,-}=\prod_iD_{i,1}$, with $A_4$ specifying the
column. On $|\psi_\xi\rangle$ the $ZZ$ and $XX$ correlations are
$1$ and $\sin(2\xi)$, and the mixed ones vanish.
Both settings at $D_4$ measure $Z$ on the fourth link, so only
its $ZZ$ correlation contributes and the result is independent of $\eta$.
The GHZ state gives unit correlations for $Z^{\otimes4}$ and
$X^{\otimes4}$ and zero for mixed strings. Since the two modes at
$A_4$ have $Z$ components $p$ and $1-p$, the fourth roots factor as
\[
 |T^{(4)}_{sr}|^{1/4}=v^{5/4}x_s y_r,\qquad
 x=\frac{(1,\tau^{3/2})\trans}{(1+\tau^2)^{3/8}},\qquad
 y=(p^{1/4},(1-p)^{1/4})\trans .
\]

Luo's two-term inequality has classical bound one. Allow
arbitrary input and output relabelings and any tuple of inputs
at the $D_i$ for each term. Only the all-zero and all-one tuples
can contribute, selecting respectively the all-plus and all-minus
modes on the first three leaves. Up to signs and order the
remaining choice is the permutation of the two modes at $A_4$.
Since $x_+\geq x_-$ and $y_+\geq y_-$, the largest score is
$v^{5/4}\max\{x_+y_++x_-y_-,x_+y_-+x_-y_+\}=v^{5/4}x^{\mathsf T}y$,
where $x^{\mathsf T}y=(3^{1/4}+\tau^{3/2})/
[\sqrt2(1+\tau^2)^{3/8}]$.

For the fixed measurements and row assignment, any nonzero
nonnegative $W$ obeys, by Eq.~\eqref{eq:sm-single-classical},
\[
\frac{\mathcal S(1)}{\beta_{\mathrm C}}
=\frac{x^{\mathsf T}Wy}{\|W\|_{4\to4}}
\leq\|x\|_{4/3}\|y\|_4=(1+\tau^2)^{3/8}.
\]
To attain both norm bounds with $W=uw^{\mathsf T}$, take
$u_i\propto x_i^{1/3}$ and $w_i\propto y_i^3$. This gives
$W=(1,\sqrt{\tau})^{\mathsf T}(p^{3/4},(1-p)^{3/4})$.
Indeed, $Wy=(1,\sqrt\tau)^{\mathsf T}$ has norm
$\|Wy\|_4=(1+\tau^2)^{1/4}=\beta_{\mathrm C}$ by the rank-one
formula. These weights are optimal for this assignment.
Equation~\eqref{eq:sm-visibility} gives
$v_{\mathrm c}^{\mathrm{MGWM}}=(1+\tau^2)^{-3/10}
\leq v_{\mathrm c}^{\mathrm L}=(x^{\mathsf T}y)^{-4/5}$.
Equality holds exactly when $x_i^{4/3}\propto y_i^4$
in H\"older's inequality, or equivalently
$\tau^2=(1-p)/p=1/3$.
The advantage is strict at every other angle in the family.
In particular, let $\theta_0\simeq0.1322195$ be the solution of
$x^{\mathsf T}y=1$. The left side increases with $\tau$ since
its derivative has the sign of $2+\tau^2-3^{1/4}\sqrt{\tau}>0$.
For $0<\theta\leq\theta_0$, these measurements give
$v_{\mathrm c}^{\mathrm{MGWM}}<1\leq v_{\mathrm c}^{\mathrm L}$.
At $v=1$ our test therefore detects nonlocality missed by Luo's
inequality throughout this interval.
At $\tau=1$ we recover the weights in the main text. The two
thresholds are $v_{\mathrm c}^{\mathrm{MGWM}}\simeq0.812252$ and
$v_{\mathrm c}^{\mathrm L}\simeq0.829696$.

\subsection{Fixed measurements in the six-source network}
\label{sm:E5}

For the third row of Table~II we use the
four-input version of the six-party network in Example~2 of
Ref.~\cite{Xiao2026Unbounded} [Sec.~V, Fig.~2 and Eq.~(12)]. We denote party
$\mathscr A_i$ by $i$ for $i\in[6]$. Six independent sources distribute
noisy $|\Phi^+\rangle$ states on links $(1,2)$, $(2,4)$, $(3,4)$,
$(4,6)$, $(5,4)$, and $(6,2)$. The leaves are
$\mathcal I=\{1,3,5\}$, so $M=6$ and $k=3$. For inputs
$x,j\in\{1,2,3,4\}$ the leaves use $A_{i,x}=O((x-1)\pi/4)$
and the other parties use $B_{i,j}=O((2j-1)\pi/8)^{\otimes d_i}$,
where $(d_2,d_4,d_6)=(3,4,2)$ are the respective degrees.
Put $\bs_j=B_{2,j}B_{4,j}B_{6,j}$.

A link measured at angles $\phi,\phi'$ contributes
$v\cos(\phi-\phi')$, so each internal link contributes $v$.
For Eq.~\eqref{eq:sm-chain} the successive half-sums at the
leaves have length $\cos(\pi/8)$ and point along the receiving
angles, including the last term with $A_{i,5}=-A_{i,1}$.
Thus $J_j=v^6\cos^3(\pi/8)$ and
$\mathcal S_{\mathrm{ch}}=4v^2\cos(\pi/8)$. For any local relabeling, distinct leaf axes have angular
separation at least $\pi/4$ modulo $\pi$. Thus each signed half-sum
has length at most $\cos(\pi/8)$, and no internal link contributes
more than $v$ in magnitude. The stated settings saturate this bound
on every term. The classical bound three yields $v_{\mathrm c}^{\mathrm{ch}}=[3/(4\cos(\pi/8))]^{1/2}
\simeq0.900996$.

We now pair inputs two steps apart. Set
$W^{(1,3)}=W^{(2,4)}=\id_2$ and all other blocks to zero.
For each row, expand the product of the three leaf modes
with the assigned $\bs_j$. Each term is a full correlator for
one of the original input combinations. For example,
$T^{(3)}_{(1,3),++}$ is the average of the eight correlators
with $x_1,x_3,x_5\in\{1,3\}$ and $\bs_2$. The difference modes
use signed averages of the same form. Each leaf mode has
length $1/\sqrt2$, and we use the following assignment.
\[
\begin{array}{c|cccc}
(e,s)&((1,3),+)&((1,3),-)&((2,4),+)&((2,4),-)\\
\bs_{e,s}&\bs_2&\bs_4&\bs_3&\bs_1\\
\text{Leaf angle}&\pi/4&-\pi/4&\pi/2&0\\
\text{Receiving angle}&3\pi/8&7\pi/8&5\pi/8&\pi/8
\end{array}
\]
Each leaf link contributes $v\cos(\pi/8)/\sqrt2$ in magnitude,
and each internal link contributes $v$. Only row $((1,3),-)$
has a negative sign, which drops out of the score. All four terms
therefore have cube root $v^2\cos(\pi/8)/\sqrt2$, giving
$\mathcal S=2\sqrt2\,v^2\cos(\pi/8)$. By
Corollary~4 with $m=2$ and $\eta=0$,
each pair has classical
bound one, attained on both pairs by constant outputs.
Consequently $v_{\mathrm c}^{\mathrm{MGWM}}=
[\sqrt2\cos(\pi/8)]^{-1/2}\simeq0.874852$. Only our test
violates its classical bound for
$v_{\mathrm c}^{\mathrm{MGWM}}<v\leq v_{\mathrm c}^{\mathrm{ch}}$
in this comparison.

% ===== Section F =====
\section{Multi-input networks with multipartite sources}
\label{sm:F}

We first derive the three visibility comparisons in Fig.~4 for
$\mathcal N_0$ in Fig.~5(a). We then use a different choice of
parties to distinguish the two topologies in Fig.~5.

\subsection{Common realization and critical visibility}
\label{sm:F1}

In $\mathcal N_0$ the recipient sets of sources
$\mathscr S_1,\ldots,\mathscr S_4$, in order, are
$(A_1,B_1,C)$, $(A_2,B_1,C)$, $(A_3,B_2,C)$, and $(A_4,B_2)$.
We select $A_1,\ldots,A_4$, so $M=k=4$. Use the independent
white-noise model of Eq.~\eqref{eq:sm-visibility} with pure
components $|\mathrm{GHZ}_3\rangle$ for the first three sources
and $|\Phi^+\rangle$ for the fourth. The panels vary one
feature of the test at a time.

\begin{center}
\renewcommand{\arraystretch}{1.20}
\setlength{\tabcolsep}{12pt}
\begin{tabular}{@{}lll@{}}
\toprule
Figure & Held fixed & Varied \\
\midrule
4(a) & Earlier measurements, complete-graph construction, $W^e=\diag(2/3,1)$ & Number of inputs $m$ \\
4(b) & All measurements at $m=4$, $W^e=\diag(2/3,1)$ on active edges & Active edge set $E_W$ \\
4(c) & All measurements at $m=4$, $E_W$, diagonal weights & Off-diagonal weights \\
\bottomrule
\end{tabular}
\end{center}

\noindent\textit{Measurement settings.}---%
Party $A_i$ ($i\in[4]$) measures $A_{i,x}=O_{\mathrm{XY}}(\varphi_x)$,
where $O_{\mathrm{XY}}(\varphi)=\cos\varphi\,X+\sin\varphi\,Y$.

For $e=(u,w)$ with $u<w$, write
$\ell_{e,s}e^{\mathrm i\beta_{e,s}}
=(e^{\mathrm i\varphi_u}+s e^{\mathrm i\varphi_w})/2$,
with $\ell_{e,s}\geq0$. Thus $R_{i,e,s}=\ell_{e,s}O_{\mathrm{XY}}(\beta_{e,s})$,
$c_e:=\ell_{e,+}=|\cos[(\varphi_u-\varphi_w)/2]|$, and
$d_e:=\ell_{e,-}=|\sin[(\varphi_u-\varphi_w)/2]|$.
The sum and difference of two unit vectors are orthogonal.
For equal or antipodal phases one mode vanishes. Only in this
case do we choose the undefined phase so that
$\beta_{e,+}=\beta_{e,-}+\pi/2$ modulo $2\pi$.
Thus the observables $E_{e,s}=O_{\mathrm{XY}}(-\beta_{e,s})$ anticommute for opposite
signs, so $L_{e,s}=\cos\delta\,E_{e,s}+\sin\delta\,E_{e,-s}$
also squares to the identity, with $\delta=\pi/12$.

In row $(e,s)$, parties $B_1,B_2,C$ measure
$E_{e,s}\otimes E_{e,s}$, $E_{e,s}\otimes L_{e,s}$, and
$X^{\otimes3}$, respectively. The factors follow source orders
$(1,2)$, $(3,4)$, and $(1,2,3)$. Each receiver uses one input
per active row, shared by both columns. With $L$ active edges
we use $n=2L$ rows. Figure~4(a) uses $m(m-1)$
receiver labels. Figures~4(b) and 4(c) retain the same data
for $m=4$ with all twelve labels available, even when only
a subset contributes.

\smallskip
\noindent\textit{Correlators and visibility.}---%
Since $O_{\mathrm{XY}}(\varphi)|0\rangle=e^{\mathrm i\varphi}|1\rangle$
and $O_{\mathrm{XY}}(\varphi)|1\rangle=e^{-\mathrm i\varphi}|0\rangle$,
the full equatorial correlation of either pure state is the
cosine of the sum of its measurement angles. Each GHZ
source therefore gives $v\ell_{e,s}$. The Bell source gives
$v\ell_{e,r}\cos\delta$ if $r=s$ and $v\ell_{e,r}\sin\delta$
otherwise. Their~product~yields
\begin{equation}
\label{eq:sm-four-block}
T_e^{(4)}=v^4\begin{pmatrix}
c_e^4\cos\delta&c_e^3d_e\sin\delta\\
d_e^3c_e\sin\delta&d_e^4\cos\delta
\end{pmatrix}.
\end{equation}
The tilt $\delta=\pi/12$ keeps the diagonal factor $\cos\delta$
close to one while allowing the off-diagonal weights in
Fig.~4(c) to exploit the terms proportional to $\sin\delta$.
For the measurement graph $G=([m],E_W)$ in Figs.~4(a) and
4(b), take $W^e=\diag(2/3,1)$ on every active
edge and zero elsewhere. With $C_\delta=(\cos\delta)^{1/4}$,
$\mathcal S_G(v)=v C_\delta\sum_{e\in E_W}(2c_e+3d_e)/3$.

\smallskip
\noindent\textit{From sign strings to cuts.}---%
For $W^e=\diag(\lambda,1)$ with $0<\lambda\leq1$, each row has
only one active term. Absorb $\lambda$ into the plus row at
each of the four leaves. The resulting Case~I matrices coincide,
so Corollary~2 reduces the classical bound to
a maximization over one sign string. An edge contributes $1$ when
its endpoints have opposite signs and $\lambda$ otherwise.
Hence $\beta_\C(G)=\lambda L+(1-\lambda)\operatorname{MaxCut}(G)$.
For $\lambda<1$ this is strictly below $L$ exactly when $G$
contains an odd cycle. At $\lambda=2/3$, Eq.~\eqref{eq:sm-visibility} gives
\begin{equation}
\label{eq:sm-cut}
\beta_{\mathrm C}(G)=\frac{2L+\operatorname{MaxCut}(G)}{3},
\qquad
v_{\mathrm c}(G)=\frac{2L+\operatorname{MaxCut}(G)}
{C_\delta\sum_{e\in E_W}(2c_e+3d_e)} .
\end{equation}

Thus an exact classical bound yields
$\operatorname{MaxCut}(G)=3\beta_\C(G)-2L$. Removing isolated
vertices preserves both $L$ and the maximum cut size.

\subsection{Increasing the number of measurement inputs}
\label{sm:F2}

We ask whether adding inputs to the complete graph $K_m$
lowers the threshold when all earlier measurements are retained.
For Fig.~4(a) use the first $m$ phases of a nested sequence
starting with $(0,\pi/2,\pi,3\pi/2)$. Whenever $m_0=2^j\geq4$
phases have been specified, append
$\varphi_{m_0+u}=\varphi_u+\pi/m_0$ for $1\leq u\leq m_0$.
This inserts the midpoints of a regular $m_0$-gon and preserves
all previous observables. Write $\Sigma_m=\sum_{1\leq u<w\leq m}
(2c_{(u,w)}+3d_{(u,w)})$. Since
$\operatorname{MaxCut}(K_m)=\lfloor m^2/4\rfloor$,
Eq.~\eqref{eq:sm-cut} gives
$v_{\mathrm c}(m)=[m(m-1)+\lfloor m^2/4\rfloor]/(C_\delta \Sigma_m)$.

\smallskip
\noindent\textit{Exact recurrence.}---%
For $m\geq4$ write $m=m_0+r$ with $m_0$ the largest power of two
at most $m$, $0\leq r<m_0$, and $x=\pi/(2m_0)$. The initial
values are $\Sigma_0=\Sigma_1=0$, $\Sigma_2=5/\sqrt2$, and $\Sigma_3=3+5\sqrt2$.
Summing first over old pairs, then over new pairs, and finally
over pairs with one vertex of each type gives
\begin{equation}
\label{eq:sm-recurrence}
\Sigma_{m_0+r}=\frac{5m_0}{2}\cot x-m_0+\Sigma_r+5r\csc x .
\end{equation}
Indeed, from each old vertex the sine lengths sum to
$\sum_{j=1}^{m_0-1}\sin(j\pi/m_0)=\cot x$. A half-turn converts
the absolute cosines to sines, with subtraction of the self-term
giving $\cot x-1$. Multiplying the weighted sum by $m_0/2$
counts each old pair once. The new vertices are a common
rotation of the first $r$ vertices. From each new vertex, the
sum to the old vertices for either length is
$\sum_{j=0}^{m_0-1}\sin[(j+1/2)\pi/m_0]=\csc x$. Both sine sums
follow from a geometric series.

\smallskip
\noindent\textit{Asymptotic behavior.}---%
The recurrence separates the quadratic growth of $\Sigma_m$ from
a remainder that grows at most logarithmically. Set
$\Delta_m=5m^2/\pi-m-\Sigma_m$. Subtraction gives
$\Delta_{m_0+r}-\Delta_r=(5m_0/2)(1/x-\cot x)-5r(\csc x-1/x)$.
For $0<x\leq\pi/8$, the inequalities
$x-x^3/6\leq\sin x\leq x\leq\tan x$ and $\cos x\geq1-x^2/2$
give $0\leq1/x-\cot x\leq x/2$ and
$0\leq\csc x-1/x\leq x/(6-x^2)\leq x/4$.
Both terms in the difference lie in $[0,5\pi/8]$, so
$|\Delta_{m_0+r}-\Delta_r|<2$. Since $r+1\leq(m+1)/2$,
induction from $m=0,1,2,3$ gives $|\Delta_m|\leq h_m:=2\log_2(m+1)$.
Consequently
$v_{\mathrm c}(m)\to\pi/(4C_\delta)\simeq0.792235$,
whereas $v_{\mathrm c}(2)=3\sqrt2/(5C_\delta)\simeq0.855914$.

\smallskip
\noindent\textit{Global minimum.}---%
The regular octagon supplies two equal candidate minima.
Each vertex contributes equally to the sum of incident terms,
which counts each edge in $\Sigma_8$ twice. Deleting one vertex
therefore removes $2\Sigma_8/8$, so $\Sigma_7=3\Sigma_8/4$. The numerator of
$v_{\mathrm c}$ changes from $72$ to $54$ in the same proportion.
Thus $v_{\mathrm c}(7)=v_{\mathrm c}(8)\simeq0.784757$.
We use analytic bounds to exclude $m\geq128$ and the recurrence
to check the remaining finite range.
For $m\geq128$ the bound on $\Delta_m$ gives
\[
\frac{5/4-1/m-1/(4m^2)}{C_\delta(5/\pi+h_m/m^2)}
\leq v_{\mathrm c}(m)\leq
\frac{5/4}{C_\delta(5/\pi-1/m-h_m/m^2)} .
\]
As $h_m/m^2$ decreases, the lower bound increases and the upper
bound decreases. Evaluation at $128$ gives
$0.7868<v_{\mathrm c}(m)<0.7966$ throughout this range.
For $3\leq m\leq127$ excluding $7,8$, Eq.~\eqref{eq:sm-recurrence}
gives $0.785<v_{\mathrm c}(m)<0.802$. To check these finite
bounds, start with $\sin(\pi/4)=\cos(\pi/4)=1/\sqrt2$,
use positive half-angle square roots for each successive $x$,
and evaluate the recurrence with outward-rounded interval
arithmetic at 55 decimal digits, using
$\cos\delta=(\sqrt6+\sqrt2)/4$.

Together these bounds show that only $m=7,8$ attain the global
minimum for this sequence. Every $m\geq3$ improves
on two inputs, although the dependence is nonmonotonic, as
$v_{\mathrm c}(5)\simeq0.789765<v_{\mathrm c}(6)\simeq0.789808$.

\subsection{Selecting the measurement graph}
\label{sm:F3}

For Fig.~4(b) retain the first four phases. The antipodal
pairs $(1,3),(2,4)$ have $(c_e,d_e)=(0,1)$, and the other
four have $c_e=d_e=1/\sqrt2$. If $a(G)$ counts the active
antipodal pairs, the denominator of Eq.~\eqref{eq:sm-cut}
is $C_\delta[5(L-a(G))/\sqrt2+3a(G)]$. At fixed $L$, fewer antipodal pairs increase the denominator.
The two antipodal edges alone give $v_{\mathrm c}=1/C_\delta>1$.

There are three perfect matchings for $L=2$ and sixteen spanning
trees for $L=3$ (four stars and twelve paths). All are bipartite,
and $a(G)=0$ is attainable at both $L=2$ and $L=3$. For $L=4$ the
possibilities are a four-cycle (maximum cut four) and a triangle
with a pendant edge (maximum cut three). The latter requires at least
one antipodal pair. With exactly one such pair it gives a lower
threshold than the best cycle since $11/(3+15/\sqrt2)<12/(20/\sqrt2)$.
For $L=5,6$ the maximum cut is four and the smallest possible
$a(G)$ is $L-4$. This proves the minima in Table~\ref{tab:sm-graphs}.

\begin{inlinetable}
\caption{Thresholds for Fig.~4(b). For each $L$, we count
all graphs covering the four inputs and give the active edges $E_W$,
antipodal pair count $a(G)$, and maximum cut size of one graph
attaining the minimum.}
\label{tab:sm-graphs}
\setlength{\tabcolsep}{9pt}
\begin{tabular}{cclccc}
\toprule
$L$ & Graphs & $E_W$ & $a(G)$ & $\operatorname{MaxCut}(G)$ & $\min v_{\mathrm c}$\\
\midrule
2 & 3  & $\{(1,2),(3,4)\}$                         & 0 & 2 & 0.855914\\
3 & 16 & $\{(1,2),(3,4),(2,3)\}$                   & 0 & 3 & 0.855914\\
4 & 15 & $\{(1,2),(3,4),(2,3),(1,3)\}$             & 1 & 3 & 0.815468\\
5 & 6  & $\{(1,2),(3,4),(2,3),(1,3),(1,4)\}$       & 1 & 4 & 0.823810\\
6 & 1  & $\{(1,2),(3,4),(2,3),(1,3),(1,4),(2,4)\}$ & 2 & 4 & 0.801269\\
\bottomrule
\end{tabular}
\end{inlinetable}

The minima at $L=2,3$ equal the two-input threshold, and $K_4$
gives the overall minimum, equal to $v_{\mathrm c}(4)$ in
Fig.~4(a). The best four-edge graph
outperforms every five-edge graph. To see why, add $(1,4)$
to the four-edge graph in Table~\ref{tab:sm-graphs}. The
maximum cut grows from three to four. By Eq.~\eqref{eq:sm-cut},
the classical bound grows by a factor $14/11$, while the
noiseless score grows by only
$(3+20/\sqrt2)/(3+15/\sqrt2)<14/11$.
The threshold therefore rises even though the extra edge
increases the measured score.

\subsection{Tuning the weight matrices}
\label{sm:F4}

\noindent\textit{Two disjoint edges.}---%
For Fig.~4(c) keep the same four-input measurements and the
two edges $(1,2),(3,4)$. On both use Eq.~\textup{\normalfont (14)},
$W(t)=\bigl(\begin{smallmatrix}2/3&t\\t/4&1\end{smallmatrix}\bigr)$,
$0\leq t\leq1$. With $\kappa_0=5C_\delta/(3\sqrt2)$ and
$\kappa_1=5(\sin\delta)^{1/4}/(4\sqrt2)$, Eq.~\eqref{eq:sm-four-block}
gives $\mathcal S(v,t)=2v(\kappa_0+t\kappa_1)$. The two disjoint pairs
attain their classical bounds simultaneously as in
Sec.~\ref{sm:E2}. Thus Eq.~\eqref{eq:sm-single-classical}
gives $\beta_{\mathrm C}(t)=2\|W(t)\|_{4\to4}$ and
$v_{\mathrm c}(t)=\|W(t)\|_{4\to4}/(\kappa_0+t\kappa_1)$.

\smallskip
\noindent\textit{Locating the optimum.}---%
To make the normalized matrix affine, use the increasing parameter
$u=t(\kappa_0+\kappa_1)/(\kappa_0+t\kappa_1)$, which maps $[0,1]$ onto itself.
Then $A(u):=W(t)/(\kappa_0+t\kappa_1)=(1-u)W(0)/\kappa_0+uW(1)/(\kappa_0+\kappa_1)$.
Both $v_{\mathrm c}=\|A(u)\|_{4\to4}$ and its fourth power are
convex in $u$. Since $A(u)$ is entrywise nonnegative, we can
restrict the maximization to $y\geq0$ with $\|y\|_4=1$.
Setting $z=y_1^4$ gives
\[
V(u):=\|A(u)\|_{4\to4}^4=\max_{0\leq z\leq1}F(u,z),\qquad
F(u,z)=\left\|A(u)\begin{pmatrix} z^{1/4}\\ (1-z)^{1/4}\end{pmatrix}\right\|_4^4 .
\]
For $u>0$ the expansion of $F$ is affine in $z$ plus a positive
linear combination of $z^{j/4}(1-z)^{1-j/4}$ for $j=1,2,3$.
These terms are strictly concave with slopes $+\infty$ and
$-\infty$ at the two endpoints. Thus the unique maximizer
$z_u$ solves $\partial_z F(u,z_u)=0$ in $(0,1)$.
Since $\partial_z^2 F(u,z_u)<0$, the implicit function theorem
makes $z_u$ differentiable. The chain rule then gives
$V'(u)=\partial_u F(u,z_u)$.

Set $t_-=0.366286670143$ and $t_+=0.366286670144$.
At each endpoint, 115 bisections of $[0,1]$ using the sign of
$\partial_z F$ enclose $z_u$. Evaluating $\partial_u F$ on
these enclosures with outward-rounded interval arithmetic at
55 decimal digits gives $V'(u(t_-))\simeq-8.14\times10^{-13}$
and $V'(u(t_+))\simeq5.50\times10^{-13}$. Convexity brackets
the global minimum between these parameters. The endpoint
values and the supporting tangent at $u(t_-)$ bound the
minimum to the reported precision, giving
$t_{\mathrm{opt}}\simeq0.366287$ and
$v_{\mathrm c}^{\min}\simeq0.780435$.

At the endpoints $v_{\mathrm c}(0)\simeq0.855914$ and
$v_{\mathrm c}(1)\simeq0.847212$. Convexity in $u$ therefore
gives $v_{\mathrm c}(t)<v_{\mathrm c}(0)$ for every $0<t\leq1$.
With four inputs and two pairs the optimized threshold is
below both the minimum at seven and eight inputs in Fig.~4(a)
and the six-edge minimum in Fig.~4(b).

\subsection{Distinguishing network topologies with the same leaves}
\label{sm:F5}

The networks in Fig.~5 have the same source counts, leaves,
and party degrees. In $\mathcal N_1$ the recipient sets in
source order are $(A_1,B_1,C)$, $(A_2,B_2,C)$, $(A_3,A_4,B_1)$,
and $(B_2,C)$.
We first ask whether the four leaves alone reveal the difference
in source assignments.

\smallskip
\noindent\textit{Two-input leaf-count test.}---%
The leaf-count criterion in Sec.~VI of Ref.~\cite{Xiao2026Unbounded}
was derived for bipartite sources. We evaluate the same two-input
statistic directly on both networks with multipartite sources,
since $A_3,A_4$ share a source on $\mathcal N_1$.
For $e=(1,2)$ write {the two-input expression} with $W=I_2$ as
$\mathcal S_{\mathrm{leaf}}=\sum_{s=\pm1}
|J_s|^{1/4}$ with $J_s=\langle B_s\prod_{i=1}^4R_{i,e,s}\rangle$,
where $B_s$ is the product of the three nonleaf observables.
On either topology $A_1,A_2,A_3$ have disjoint source sets.
Apply Cauchy--Schwarz to $\prod_{i=1}^3R_{i,e,s}$ and
$B_s R_{4,e,s}$. Independence of the first three parties and
$B_s^2\preceq\id$ give $|J_s|^2\leq\prod_{i=1}^4\langle R_{i,e,s}^2\rangle$.
Hence $|J_s|^{1/2}\leq\frac14\sum_i\langle R_{i,e,s}^2\rangle$
by the arithmetic--geometric mean inequality. Since
$\sum_s R_{i,e,s}^2=(A_{i,1}^2+A_{i,2}^2)/2\preceq\id$,
we obtain $\mathcal S_{\mathrm{leaf}}^2\leq2\sum_s|J_s|^{1/2}\leq2$.

Corollary~4 at $\eta=0$ attains this bound on $\mathcal N_0$.
On $\mathcal N_1$, let sources $\mathscr S_1,\mathscr S_2,
\mathscr S_3$ distribute Bell pairs $|\Phi^+\rangle$ on
$A_1B_1$, $A_2B_2$, and $A_3A_4$, with product states on
unused systems. Each leaf uses $(Z+X)/\sqrt2$ and $(Z-X)/\sqrt2$.
The partners of $A_1,A_2$ use $Z$ and $X$ in the $+$ and $-$
rows, respectively, with identities elsewhere. Each of the
first two pairs contributes $1/\sqrt2$ and the last contributes
$1/2$, so $|J_s|=1/4$ in both rows. The tight quantum bound is
thus $\sqrt2$ on both networks. This particular upper bound
cannot distinguish them.

\smallskip
\noindent\textit{Choosing parties that distinguish the networks.}---%
We replace
$A_1,A_2$ by the nonleaf $B_1$ and test the triple $A_3,A_4,B_1$.
In $\mathcal N_0$ the parties $A_3,A_4,B_1$
receive sources $\{\mathscr S_3\}$, $\{\mathscr S_4\}$, and
$\{\mathscr S_1,\mathscr S_2\}$, respectively. These sets are
disjoint. In $\mathcal N_1$ the same three parties share
$\mathscr S_3$.
Theorem~1 therefore gives the tight quantum
bound for this triple on $\mathcal N_0$. On $\mathcal N_1$ the
independence hypothesis fails. A single realization exceeding
the $\mathcal N_0$ bound suffices to separate the candidates.

Give $A_3,A_4,B_1$ three inputs each. On both edges
$(1,2),(1,3)$ take
$W^e=\bigl(\begin{smallmatrix}1&1/3\\0&1\end{smallmatrix}\bigr)$.
At each of $A_1,A_2,B_2,C$ assign labels $1,2,3,4$ to
$((1,2),+),((1,2),-),((1,3),+),((1,3),-)$, respectively.
Writing $\mathcal B_{e,s}$ for the product of these four observables,
we evaluate Eq.~\textup{\normalfont (7)} on both networks.
Ordering the selected parties as $(A_3,A_4,B_1)$ gives
$T_{e,sr}^{(3)}=\langle\mathcal B_{e,s}R_{1,e,s}R_{2,e,s}R_{3,e,r}\rangle$.

\smallskip
\noindent\textit{Tight bound on $\mathcal N_0$.}---%
For one edge $e$, set $a=a_{e,+}$, $b=b_{e,+}$, and $c=3^{-6/5}$.
For $k=3$, Eq.~\textup{\normalfont (9)} gives the single-edge
quantum bound
\[
\max_{0\leq a,b\leq1}
\left\{a^{1/3}\big[b^{1/5}+c(1-b)^{1/5}\big]^{5/6}
+(1-a)^{1/3}(1-b)^{1/6}\right\}.
\]
By H\"older's inequality the maximum of
$u a^{1/3}+v(1-a)^{1/3}$ for $u,v\geq0$ is
$(u^{3/2}+v^{3/2})^{2/3}$, attained when
$a:(1-a)=u^{3/2}:v^{3/2}$ for $(u,v)\ne(0,0)$.
With $x=[b/(1-b)]^{1/5}$, the remaining objective is
$g(x)=[(x+c)^{5/4}+1]^{2/3}/(1+x^5)^{1/6}$ for $x\geq0$,
including the limit at infinity. Differentiation gives
$\sgn g'(x)=\sgn\{1-x^4[c+(x+c)^{-1/4}]\}$.
The subtracted term increases strictly from zero to infinity,
so the unique maximizer is $x_*\simeq0.9516523682$.
Equation~\eqref{eq:sm-completion} extends both optimal matrices
to three inputs while preserving the two edges' common optimum.
Theorem~1 therefore gives the tight bound
$\beta_{\mathrm Q}(\mathcal N_0)=2g(x_*)\simeq3.1480671441$
for arbitrary independent sources and binary measurements
in arbitrary finite local dimensions.

\smallskip
\noindent\textit{A realization on $\mathcal N_1$.}---%
Use $|\mathrm{GHZ}_3\rangle$ on each of the first three sources
and $|\Phi^+\rangle$ on the fourth. Table~\ref{tab:sm-n1}
specifies the measurements, with
$M_\pm=(\sqrt3\,Z_3\pm Y_3)/2$ on a source-3 qubit.
All observables square to the identity.

\begin{inlinetable}
\caption{Binary projective measurements on $\mathcal N_1$.
Subscripts on Pauli matrices identify the source. Products act
on distinct qubits, with identities on omitted factors.
$\id$ gives the deterministic outcome $+1$. In the lower panel
the signs in parentheses denote the row index $s$ of $(e,s)$.}
\label{tab:sm-n1}
\setlength{\tabcolsep}{12pt}
\begin{tabular}{cccc}
\toprule
Party & Input 1 & Input 2 & Input 3\\
\midrule
$A_3$ & $\id$ & $Z_3$ & $M_+$\\
$A_4$ & $\id$ & $Z_3$ & $M_+$\\
$B_1$ & $X_1$ & $X_1 M_-$ & $X_1 M_+$\\
\midrule
Party & \multicolumn{2}{c}{Inputs 1, 3 ($+$)} & Inputs 2, 4 ($-$)\\
\midrule
$A_1$ & \multicolumn{2}{c}{$X_1$} & $Y_1$\\
$A_2$ & \multicolumn{2}{c}{$X_2$} & $Y_2$\\
$B_2$ & \multicolumn{2}{c}{$X_2 X_4$} & $X_2 Z_4$\\
$C$ & \multicolumn{2}{c}{$X_1 X_2 X_4$} & $Y_1Y_2 Z_4$\\
\bottomrule
\end{tabular}
\end{inlinetable}

Sources $\mathscr S_1$ and $\mathscr S_2$ each contribute
$\langle XXX\rangle=1$ in the $+$ row and
$\langle YXY\rangle=-1$ in the $-$ row. Source $\mathscr S_4$
gives $\langle XX\rangle=\langle ZZ\rangle=1$, so the
combined factors are $(+1)^3=1$ and $(-1)^2(+1)=1$, respectively.
On $\mathscr S_3$ the
second settings of each edge are $U$ at $A_3,A_4$ and $V$ at
$B_1$, with $(U,V)=(Z,M_-)$ for $(1,2)$ and $(M_+,M_+)$
for $(1,3)$. Write $u_z,v_z$ for their $Z$ components.
Since $X^{\otimes3}|\mathrm{GHZ}_3\rangle=|\mathrm{GHZ}_3\rangle$,
conjugation by $X^{\otimes3}$ reverses the sign of every odd
product of $Y$ and $Z$ without changing its expectation.
These moments vanish. Each two-qubit marginal is an equal mixture
of $|00\rangle$ and $|11\rangle$, so the only nonzero two-body
moment in the $YZ$ plane is $\langle ZZ\rangle=1$. Hence
\[
T_{e,sr}^{(3)}
=\tfrac18\langle(\id+sU)^{\otimes2}\otimes(\id+rV)\rangle
=\frac{1+u_z^2+2sr\,u_zv_z}{8}.
\]
\begin{samepage}
The diagonal and off-diagonal entries are $(2+\sqrt3)/8$
and $(2-\sqrt3)/8$ on $(1,2)$, and $13/32$ and $1/32$ on
$(1,3)$, respectively. Substitution gives
\[
\mathcal S(\mathcal N_1)\simeq3.2448232777
>\beta_{\mathrm Q}(\mathcal N_0)\simeq3.1480671441 .
\]
As in Eq.~\textup{\normalfont (15)}, this single strategy
suffices to rule out $\mathcal N_0$ among the two candidates.
The score on $\mathcal N_1$ is a lower bound on its quantum optimum.
\end{samepage}

% ===== References =====